\documentclass[journal]{IEEEtran}
\usepackage{amsmath,amssymb,amsfonts}
\usepackage{algorithmic}
\usepackage{algorithm}
\usepackage{array}
\usepackage[caption=false,font=normalsize,labelfont=sf,textfont=sf]{subfig}
\usepackage{textcomp}
\usepackage{stfloats}
\usepackage{xcolor}
\usepackage{url}
\usepackage{verbatim}
\usepackage{graphicx}
\usepackage{placeins}
\usepackage{cite}
\newtheorem{Lem}{\bf Lemma}

\makeatletter
\renewcommand{\ALG@name}{Algorithm}
\makeatother

\begin{document}

\title{Energy-Efficient Trajectory Optimization for Movable Antenna Systems With Residual Vibrations}

\author{Mingyu Hu,~\IEEEmembership{Graduate Student Member,~IEEE,}~Nan Liu,~\IEEEmembership{Member,~IEEE},~and Wei Kang,~\IEEEmembership{Member,~IEEE}
\thanks{This work is partially supported by the National Natural Science Foundation of China under Grants $62361146853$, and $62371129$, and~the Research Fund of the National Mobile Communications Research Laboratory, Southeast University, under Grant 2026A05.}

\thanks{Mingyu Hu and Nan Liu are with the National Mobile Communications Research Laboratory, Southeast University, Nanjing 211189, China (e-mail: myuhu@seu.edu.cn; nanliu@seu.edu.cn)}

\thanks{Wei Kang is with the School of Information Science and Engineering, Southeast University, Nanjing 211189, China (e-mail: wkang@seu.edu.cn)}
}



\maketitle

\begin{abstract}
    Movable antennas (MAs) exploit spatial degrees of freedom by flexibly adjusting antenna positions within a prescribed region. However, the flexibility of their mechanical structures can cause residual vibrations after movement ends, requiring a settling interval that reduces the available transmission time and system energy efficiency (EE). In this paper, we develop a residual vibration model for a single-user downlink system with a single MA at the base station. Based on this model, we formulate an EE maximization problem accounting for movement time, movement energy consumption, and settling time by jointly optimizing the MA acceleration, peak speed, deceleration, and transmit power. To solve this problem, we propose an alternating optimization (AO) algorithm that updates the transmit power and motion variables until convergence. The transmit-power subproblem admits an optimal solution expressed using the Lambert $W$ function, while the motion subproblem is addressed through the Dinkelbach transformation and successive convex approximation, yielding convex subproblems solved via CVX. Simulation results show that shorter movement time does not necessarily enable earlier transmission, nor does earlier transmission necessarily yield higher EE. For fixed motion trajectories, accounting for settling increases the EE-optimal transmit power by $71.23\%$ on average relative to a reference without settling, whereas trajectory optimization reduces the average difference to $0.35\%$ in the simulated settings.
    \end{abstract}


\section{Introduction}
\IEEEPARstart{A}s wireless communications evolve toward sixth-generation (6G) networks, the growing number of connected devices and increasing traffic demands place greater pressure on limited spectrum resources. Dense deployments and extensive spectrum reuse exacerbate co-channel interference, while exploiting higher-frequency bands provides additional bandwidth but poses greater challenges in propagation loss and blockage. To address these challenges, various technologies have been developed to improve effective channel conditions and mitigate interference. Massive multiple-input multiple-output (MIMO) employs large antenna arrays and spatial precoding to enhance desired signals and suppress multiuser interference\cite{6736761,6457363,wan2026scheduling}. Reconfigurable intelligent surfaces (RISs) adjust the electromagnetic responses of their elements to reshape reflected propagation paths, thereby strengthening desired links and controlling interference\cite{8811733,8741198,9326394}. Meanwhile, unmanned aerial vehicle (UAV)-enabled communications exploit flexible aerial positioning to increase the likelihood of line-of-sight links and reduce blockage\cite{wan2026qos,8660516,wan2026ckm}. However, these technologies typically employ fixed-position antenna (FPA), limiting the exploitation of spatial degrees of freedom through local antenna repositioning.
	
To overcome the limited channel adaptability of fixed array geometries, movable antennas (MAs) allow antenna elements to adjust their positions within confined regions, thereby exploiting spatial channel variations to enhance desired signals and mitigate interuser interference. Implementation approaches include motor- and microelectromechanical-system-based actuation, liquid-metal motion, structural transformation, and electronically controlled equivalent antenna repositioning~\cite{11007274}. The studies in~\cite{10318061,10243545} employed field-response channel models to characterize the relationship between antenna positions and channel responses, demonstrating improvements in channel quality and MIMO capacity over fixed-position antenna (FPA) systems. For multiuser communications, the works in~\cite{10354003,10458417} jointly optimized antenna positions and spatial signal processing, demonstrating the benefits of MAs in suppressing interuser interference. However, realizing these gains requires channel state information (CSI) across candidate antenna positions. To reduce the measurement burden, the authors in~\cite{10497534,10659325} reconstructed the spatial channels from measurements at a limited number of positions using compressed sensing and tensor decomposition, respectively. Nevertheless, channel estimation errors remain unavoidable, motivating robust MA position and beamforming designs to mitigate the resulting performance degradation~\cite{11000327,11389850}. Beyond CSI uncertainty, MA position optimization must also accommodate different propagation conditions. In wideband systems, a position that enhances one subcarrier may be unfavorable for others. By jointly considering the spatial and frequency responses, the work in~\cite{10709885} demonstrated that MA position optimization can improve the achievable rate of wideband communications. The benefits of MAs were further investigated under near-field propagation in~\cite{10909572,11096549}, where position optimization was shown to improve communication performance. Moreover, the study in~\cite{10684758} demonstrated that jointly designing antenna positions and transmit strategies can improve secrecy performance by enhancing legitimate reception and suppressing information leakage.

Although MAs can significantly improve communication performance, their movement consumes additional energy and occupies time otherwise available for data transmission. Consequently, an increase in communication rate does not necessarily translate into higher system EE. The numerical results in~\cite{11048972} highlight the interplay among movement time, power consumption, and EE, indicating that power consumption alone is insufficient to evaluate the overall energy efficiency. The studies in~\cite{11216118,11711580} demonstrated that jointly optimizing MA positions and communication resources can improve EE under models that do not explicitly characterize movement-dependent energy costs or movement delays. By accounting for both movement energy consumption and movement time, the authors in~\cite{11130638} showed that MAs can still achieve higher EE than FPAs despite these additional costs. However, their distance-proportional movement-energy model does not capture detailed motor characteristics. To provide a more detailed description of the driving mechanism, the work in~\cite{11503837} developed a mechanical power consumption model based on stepper motor theory and jointly optimized MA positions, moving speeds, and transmit precoding to maximize system EE.

Although movement time and movement energy consumption have been considered in MA system design~\cite{11048972,11130638,11503837}, the flexibility of the antenna mounting structure may cause residual vibrations after the carriage stops, resulting in deviations from the intended antenna position. To maintain the intended channel conditions, data transmission should begin only after the vibration-induced displacement remains within a prescribed tolerance. The studies in~\cite{zhang2026optimalillumination,song2026reconfiguring} account for settling overhead but assume a fixed settling time, thereby failing to accurately characterize the dependence of residual vibrations on the mechanical parameters. To characterize these dependencies and their impact on system EE, we consider a motor-driven MA downlink communication system with a single linear rail, where a BS equipped with a single MA serves a user equipped with a single FPA. We develop a residual vibration decay model to characterize the antenna displacement after the carriage stops and incorporate the resulting settling time into the EE optimization. The main contributions of this paper are summarized as follows.
	\begin{itemize}
		\item For a motor-driven single-rail MA communication system, we derive the mechanical energy consumption of three-phase motion from the carriage force balance and characterize the vibration response using a mass--spring--damper model. We further derive a vibration envelope bound and a conservative settling-time upper bound, explicitly linking the motion trajectory and mechanical parameters to the required settling time.
		\item We formulate an EE maximization problem accounting for movement time, settling time, movement energy, and holding energy, and jointly optimize the MA acceleration, deceleration, peak speed, and transmit power. We propose an AO algorithm that obtains the optimal transmit power for fixed motion variables using the Lambert $W$ function and combines the Dinkelbach transformation with SCA to construct convex motion subproblems solved via CVX.
		\item We derive a sufficient condition ensuring that residual vibrations remain within the prescribed tolerance from the stopping instant onward for all admissible motion profiles. When the mechanical parameters and motion limits satisfy this condition, the settling phase can be omitted, simplifying the system model and reducing computational overhead. 
		\item Simulations with MMT and MCT as baselines show that faster movement need not enable earlier transmission, nor does earlier transmission necessarily maximize EE. Settling can increase the EE-optimal transmit power, while trajectory optimization mitigates this increase. Phase cancellation produces multiple favorable motion-parameter values: the constant-speed phase introduces no additional acceleration-induced excitation and adjusts the vibration phase, enabling partial cancellation between the acceleration- and deceleration-induced responses. 
	\end{itemize}
	
	The remainder of this paper is organized as follows. Section II presents the system model and problem formulation. Section III develops the proposed algorithm. Section IV derives a sufficient condition for zero settling time. Section V presents numerical results, and Section VI concludes the paper. 

\textit{Notation:} Scalars, vectors, matrices, and sets are denoted by italic, bold lowercase, bold uppercase, and calligraphic letters, respectively, unless otherwise defined.
$\mathbb{R}$ and $\mathbb{C}$ denote the real and complex number sets; $\mathbf{0}$ and $\mathbf{e}_i$ denote the zero vector/matrix and the $i$th standard basis vector.
The operators $(\cdot)^T$, $(\cdot)^{\mathrm H}$, $(\cdot)^*$, and $\operatorname{Re}\{\cdot\}$ denote transpose, conjugate transpose, complex conjugation, and real part, respectively, and $\mathrm{j}=\sqrt{-1}$.
$|\cdot|$, $\|\cdot\|_2$, and $\|\cdot\|_F$ denote absolute value or complex modulus, the Euclidean vector norm or spectral matrix norm, and the Frobenius norm, respectively; $[a]_+=\max\{a,0\}$ and $[\mathbf A]_{ij}$ is the $(i,j)$th matrix entry.
Overdots indicate time derivatives, primes indicate derivatives of scalar functions, and $\nabla f$ and $\nabla^2 f$ denote the gradient and Hessian.
$\mathbb{E}[\cdot]$ denotes expectation, $\sim$ means ``distributed as,'' and $\mathcal{CN}(\mu,\sigma^2)$ and $\mathcal{U}(a,b)$ denote the proper complex Gaussian distribution with mean $\mu$ and variance $\sigma^2$ and the uniform distribution on $[a,b]$, respectively.
$\ln$, $\log_2$, and $\exp$ denote the natural logarithm, base-two logarithm, and exponential; $W_0$ is the principal branch of the Lambert $W$ function.
We use $\mathcal{S}(\mathbf{x},\mathbf{y})=\mathbf{x}\mathbf{y}^T+\mathbf{y}\mathbf{x}^T$, $\triangleq$ for definition, $\mathcal{O}(\cdot)$ for asymptotic complexity, and a superscript $(k)$ for the iteration index.

\begin{figure}[!t]
	\centering
	\vspace{1mm} 
	\includegraphics[width=0.9\columnwidth, keepaspectratio, trim=0 0 0 0, clip]{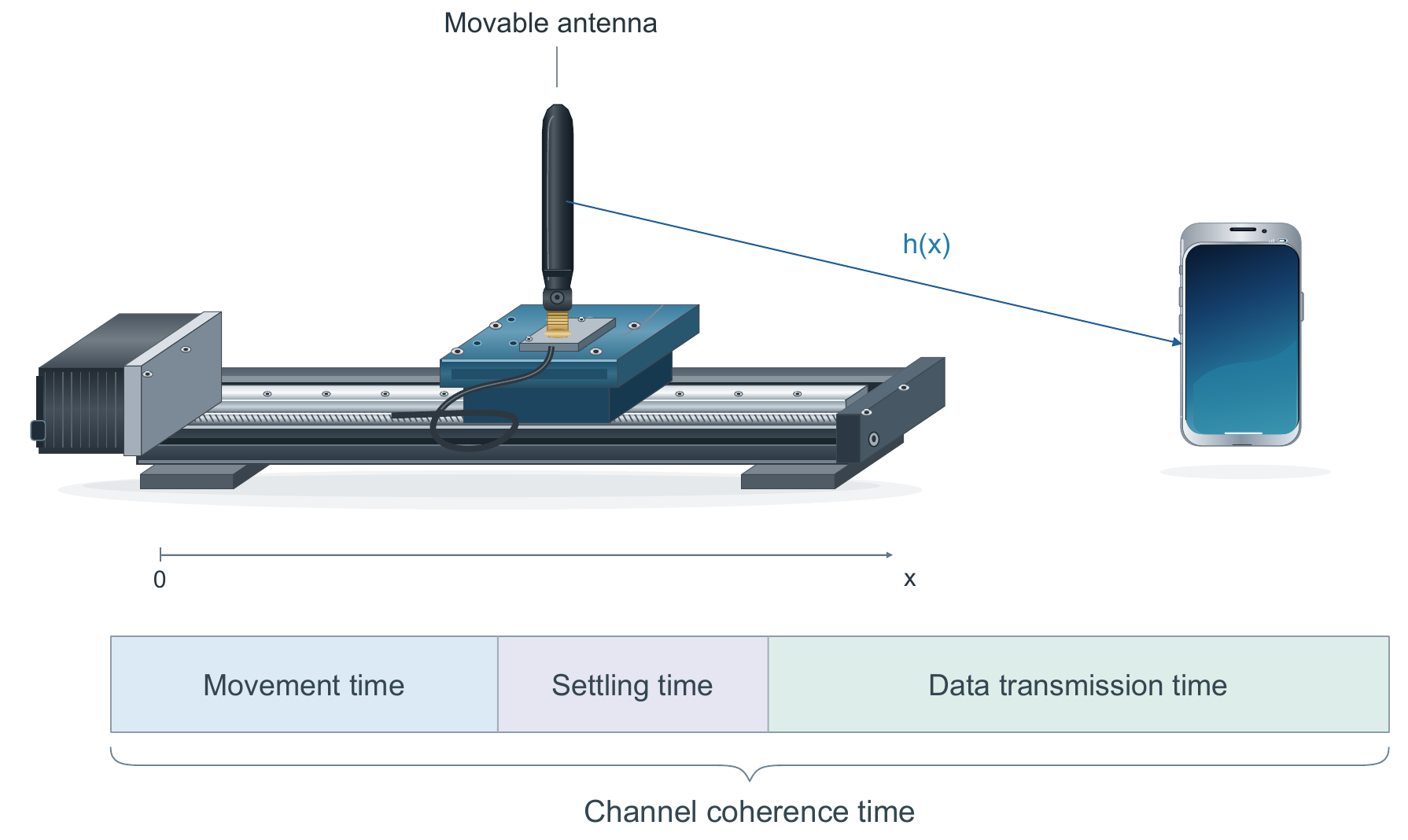}
	\caption{One-dimensional MA communication system with settling time}
	\label{fig:system_model}
	\vspace{-2mm} 
\end{figure}

\section{System Model}

In this paper, we adopt a simplified communication model to investigate the impact of settling time on system performance. As illustrated in Fig.~\ref{fig:system_model}, we consider a motor-driven MA downlink communication system with a single linear rail. A single MA is mounted on a carriage, and a motor rotates a lead screw to move the carriage along the rail~\cite{11007274}. The BS equipped with single MA serves a far-field user equipped with a single fixed-position antenna (FPA), with $N_p$ scatterers located in the vicinity of the user. Fig.~\ref{fig:system_model} also illustrates the time allocation within a channel coherence block, which consists of three phases: MA movement, settling, and data transmission.

	\subsection{Signal Model}
	In this section, we first present the received signal model and then characterize the channel between the MA and the user. As shown in Fig.~\ref{fig:system_model}, we establish a one-dimensional coordinate system with its origin at the starting point of the rail. Let $x \in \mathbb{R}$ denote the position of the MA. The received signal at the $n$-th symbol interval is given by
\begin{equation}
    y[n] = \sqrt{P}\,h(x)s[n] + z[n],
    \label{eq:received_signal}
\end{equation}
where $P$ denotes the transmit power, $h(x)$ is the position-dependent channel coefficient between the BS and the user, and $s[n]$ denotes the $n$-th transmitted symbol, normalized such that $\mathbb{E}[|s[n]|^2]=1$. Moreover, $z[n]\sim\mathcal{CN}(0,\sigma^2)$ represents the additive white Gaussian noise (AWGN) at the receiver, with noise power $\sigma^2$.
	
We adopt the field-response channel model to characterize the channel between the BS and the receiver~\cite{10318061}. Let $N_p \geq 2$ denote the total number of propagation paths, where the first path is the line-of-sight (LoS) path and the remaining $N_p-1$ paths are scattered non-line-of-sight (NLoS) paths. Let $\psi_{\ell}$ denote the azimuth angle of departure of the $\ell$-th path, measured relative to the positive direction of the rail. The corresponding direction cosine along the rail is $\mu_{\ell}=\cos(\psi_{\ell})$. Accordingly, the channel coefficient at the MA position $x$ is given by
\begin{equation}
    h(x)
    =
    \alpha_{1}e^{\mathrm{j}\frac{2\pi}{\lambda}\mu_{1}x}
    +
    \sum_{\ell=2}^{N_p}
    \alpha_{\ell}e^{\mathrm{j}\frac{2\pi}{\lambda}\mu_{\ell}x},
    \label{eq:rician_field_response_channel}
\end{equation}
where $\lambda$ denotes the carrier wavelength, and $\alpha_{\ell}$ is the complex gain of the $\ell$-th path. 


\subsection{Movement energy consumption}
In this paper, we divide the MA movement into three phases: acceleration, constant-speed motion, and deceleration. The acceleration and deceleration magnitudes are constant within their respective phases and may differ from each other. The constant-speed phase is optional, allowing both triangular and trapezoidal velocity profiles depending on the system design. To formulate the energy efficiency (EE) objective, we first characterize the instantaneous power consumption during MA movement and then derive the corresponding energy consumption. Although \cite{11503837} develops a motor power consumption model based on the motor's pull-out torque, this torque characterizes the maximum load torque that the motor can sustain without losing synchronism at a given speed. Consequently, the resulting model does not necessarily reflect the mechanical power required for a given MA motion profile. In this subsection, we derive the movement energy consumption based on the force balance of the carriage.
		
Let $x_i$ and $x_f$ denote the initial and target positions of the carriage center, respectively, yielding a movement distance of $L=|x_f-x_i|$. Let $x_b(t)$ denote the position of the carriage center at time $t$, and let $v(t)=|\dot{x}_b(t)|$ denote its speed. The movement starts at $t=0$ and ends at $t=t_m$, where $t_m$ is the total movement time. Accordingly, $x_b(0)=x_i$ and $x_b(t_m)=x_f$. The carriage moves monotonically from the initial position to the target position, starting and ending at rest, i.e., $v(0)=v(t_m)=0$. Let $a_a>0$ and $a_d>0$ denote the acceleration and deceleration magnitudes, respectively, and let $v_p>0$ denote the peak speed. The durations of the acceleration, constant-speed, and deceleration phases are denoted by $t_a$, $t_c$, and $t_d$, respectively. During acceleration, the speed increases from zero to $v_p$, yielding $v_p=a_a t_a$ and hence $t_a=v_p/a_a$. During deceleration, the speed decreases from $v_p$ to zero, yielding $v_p=a_d t_d$ and hence $t_d=v_p/a_d$. The distances traveled during acceleration and deceleration are $v_p^2/(2a_a)$ and $v_p^2/(2a_d)$, respectively, while the distance traveled during constant-speed motion is $v_p t_c$. Thus, the prescribed movement distance satisfies $L=v_p^2/(2a_a)+v_p t_c+v_p^2/(2a_d)$, from which the constant-speed duration is obtained as $t_c=L/v_p-v_p/(2a_a)-v_p/(2a_d)$. A feasible velocity profile requires $t_c\geq 0$, where $t_c=0$ and $t_c>0$ correspond to triangular and trapezoidal velocity profiles, respectively. Therefore, the total movement time is given by
\begin{equation}
    t_m
    = t_a+t_c+t_d
    = \frac{L}{v_p}
    + \frac{v_p}{2a_a}
    + \frac{v_p}{2a_d}.
    \label{eq:movement_time}
\end{equation}
The instantaneous speed is given by
\begin{equation}
    v(t)=
    \begin{cases}
        a_a t, & 0 \leq t < t_a,\\
        v_p, & t_a \leq t < t_a+t_c,\\
        v_p-a_d(t-t_a-t_c), & t_a+t_c \leq t \leq t_m.
    \end{cases}
    \label{eq:speed_profile}
\end{equation}

Let $a(t)=\dot{v}(t)$ denote the signed acceleration along the direction of motion. Within each phase, it is given by
\begin{equation}
    a(t)=
    \begin{cases}
        a_a, & 0 < t < t_a,\\
        0, & t_a < t < t_a+t_c,\\
        -a_d, & t_a+t_c < t < t_m.
    \end{cases}
    \label{eq:acceleration_profile}
\end{equation}
		
Let $m_{\mathrm{eq}}>0$ denote the known equivalent moving mass, accounting for both the translating mass and the reflected rotational inertia. Let $F_c\geq0$ denote the constant Coulomb friction force magnitude, and let $b>0$ denote the viscous resistance coefficient, such that the viscous resistance magnitude is $bv(t)$. Furthermore, let $\ell_s>0$ denote the lead of the screw, i.e., the carriage displacement per screw revolution. For an ideal, directly coupled motor--lead-screw transmission, the conversion coefficient is $k_s=2\pi/\ell_s$, and the motor angular speed is $\omega(t)=k_s v(t)$. According to Newton's second law, the equivalent motor driving force along the direction of motion is $F_m(t)=m_{\mathrm{eq}}a(t)+F_c+bv(t)$. The corresponding mechanical power is $P_{\mathrm{mech}}(t)=F_m(t)v(t)$. Substituting the acceleration profile yields
\begin{equation}
    P_{\mathrm{mech}}(t)=
    \begin{cases}
        \bigl[m_{\mathrm{eq}}a_a+F_c+bv(t)\bigr]v(t),
        & 0\leq t<t_a,\\[1mm]
        (F_c+bv_p)v_p,
        & t_a\leq t<t_a+t_c,\\[1mm]
        \bigl[F_c+bv(t)-m_{\mathrm{eq}}a_d\bigr]v(t),
        & t_a+t_c\leq t\leq t_m.
    \end{cases}
    \label{eq:mechanical_power}
\end{equation}

During deceleration, the mechanical power may become negative, indicating that the moving assembly transfers mechanical energy to the motor. We neglect motor and driver electrical losses during movement and assume that the released energy is dissipated without being returned to the power supply. Under this idealized approximation, no additional supply power is required when the mechanical power is negative. Accordingly, the movement power consumption is modeled as $P_{\mathrm{mov}}(t)=[P_{\mathrm{mech}}(t)]_+$. The resulting movement energy consumption is $E_{\mathrm{mov}}=\int_0^{t_m}P_{\mathrm{mov}}(t)\,\mathrm{d}t$.
		
The movement energy is obtained by integrating the movement power over the
three motion phases. Since the acceleration and constant-speed phases have
nonnegative mechanical power, their energy consumptions are given by
\begin{equation}
\begin{aligned}
E_a
&=\int_{0}^{t_a}
\left[m_{\mathrm{eq}}a_a+F_c+b(a_at)\right](a_at)\,\mathrm{d}t\\
&=\frac{1}{2}m_{\mathrm{eq}}v_p^2
+\frac{F_cv_p^2}{2a_a}
+\frac{bv_p^3}{3a_a},
\end{aligned}
\label{eq:acceleration_energy}
\end{equation}
where $v_p=a_at_a$ has been used in the last equality.

During the constant-speed phase, the velocity remains equal to $v_p$ and
the mechanical power is constant. Hence,
\begin{equation}
    E_c
    =\int_{t_a}^{t_a+t_c}(F_c+bv_p)v_p\,\mathrm{d}t
    =(F_cv_p+bv_p^2)t_c.
\label{eq:constant_speed_energy}
\end{equation}

For the deceleration phase, let $\tau=t-t_a-t_c$ denote the local time
measured from the beginning of deceleration. The velocity is then $u=v_p-a_d\tau,
    ~ 0\leq \tau\leq t_d,$
where $u$ is the instantaneous velocity during deceleration. Since $\mathrm{d}\tau=-\frac{\mathrm{d}u}{a_d},$
the positive mechanical energy consumed during deceleration can be written
as
\begin{equation}
    E_d^{+}
    =\frac{1}{a_d}
    \int_{0}^{v_p}
    \left[F_c+bu-m_{\mathrm{eq}}a_d\right]_{+}u\,\mathrm{d}u.
\label{eq:deceleration_energy_integral}
\end{equation}
For $b>0$, define the lower integration threshold as
\begin{equation}
    u_{\ast}
    =
    \max\left\{
        0,\,
        \frac{m_{\mathrm{eq}}a_d-F_c}{b}
    \right\}.
\label{eq:positive_power_threshold}
\end{equation}
When $u_{\ast}\geq v_p$, the mechanical power is nonpositive throughout
the deceleration phase and $E_d^{+}=0$. When $u_{\ast}<v_p$, integrating
over the interval in which the mechanical power is positive gives
\begin{equation}
    E_d^{+}
    =
    \frac{1}{a_d}
    \left[
        \frac{F_c-m_{\mathrm{eq}}a_d}{2}
        \left(v_p^2-u_{\ast}^2\right)
        +\frac{b}{3}
        \left(v_p^3-u_{\ast}^3\right)
    \right].
\label{eq:deceleration_energy_closed_form}
\end{equation}
Therefore, the total movement energy consumption is given by
\begin{equation}
\begin{aligned}
    E_{\mathrm{mov}}
    &= E_a+E_c+E_d^{+}\\
    &= \frac{1}{2}m_{\mathrm{eq}}v_p^2
    +\frac{F_cv_p^2}{2a_a}
    +\frac{bv_p^3}{3a_a}\\
    &\quad +(F_cv_p+bv_p^2)t_c+E_d^{+}.
\end{aligned}
\label{eq:total_movement_energy}
\end{equation}

\subsection{Settling Time}
We model the carriage and its drive mechanism as a rigid motion stage with ideal position tracking, neglecting structural deformation and residual oscillations of the stage. Thus, the carriage follows the prescribed trajectory and remains stationary after the movement ends. In contrast, the flexibility of the MA mounting structure gives rise to residual antenna vibration after the carriage stops. Data transmission begins only after the vibration-induced displacement has decayed sufficiently to remain within a prescribed tolerance. Accordingly, this subsection derives a conservative upper bound on the required settling time.
	
We model the dominant vibration mode of the MA mounting structure as a mass--spring--damper system. Let $x_A(t)$ denote the actual position of the MA, and define its displacement relative to the carriage as $e(t)=x_A(t)-x_b(t).$
Let $m_v>0$, $k_v>0$, and $c_v>0$ denote the equivalent modal mass, stiffness, and viscous damping coefficient, respectively. The elastic restoring force and damping force acting on the MA are $-k_v e(t)$ and $-c_v\dot{e}(t)$, respectively. According to Newton's second law,
\begin{equation}
    m_v\ddot{x}_A(t)
    =-c_v\dot{e}(t)-k_v e(t).
    \label{eq:antenna_force_balance}
\end{equation}
Substituting $\ddot{x}_A(t)=\ddot{x}_b(t)+\ddot{e}(t)$ into \eqref{eq:antenna_force_balance} and dividing both sides by $m_v$ yields
\begin{equation}
    \ddot{e}(t)
    +\frac{c_v}{m_v}\dot{e}(t)
    +\frac{k_v}{m_v}e(t)
    =-\ddot{x}_b(t).
    \label{eq:base_excited_vibration}
\end{equation}
Define the natural angular frequency and damping ratio as
   $ \omega_n=\sqrt{\frac{k_v}{m_v}}, ~\zeta=\frac{c_v}{2m_v\omega_n}.$
We consider an underdamped mode with $0<\zeta<1$. The exponential decay rate and damped angular frequency are respectively defined as
    $\delta=\zeta\omega_n,~
    \omega_d=\omega_n\sqrt{1-\zeta^2}.$
For motion along the positive rail direction, $\ddot{x}_b(t)=a(t)$, and the vibration equation becomes
\begin{equation}
    \ddot{e}(t)+2\delta\dot{e}(t)+\omega_n^2e(t)
    =-a(t).
    \label{eq:vibration_dynamics}
\end{equation}
We further assume that the MA is initially at its equilibrium position with no residual vibration, i.e.,
    $e(0)=0,~
    \dot{e}(0)=0.$

	We next derive a general solution to \eqref{eq:vibration_dynamics} that applies to all three motion phases. For an arbitrary phase, let $\tau$ denote the elapsed time measured from the beginning of that phase, and let $q$ denote the constant excitation, equal to the negative of the signed carriage acceleration. Expressed in terms of the local time $\tau$, the vibration dynamics become
    $\ddot{e}(\tau)+2\delta\dot{e}(\tau)+\omega_n^2e(\tau)=q,$
with initial conditions $e(0)=e_{\mathrm{in}}$ and $\dot{e}(0)=v_{\mathrm{in}}$, where $e_{\mathrm{in}}$ and $v_{\mathrm{in}}$ are the relative displacement and relative vibration velocity at the beginning of the phase. For a constant excitation $q$, the MA is in relative equilibrium when it maintains a fixed displacement with respect to the carriage, i.e., $e(\tau)=e_{\mathrm{eq}}$. Consequently, both its relative velocity and relative acceleration vanish, yielding $\dot{e}(\tau)=0$ and $\ddot{e}(\tau)=0$. Substituting these conditions into the vibration dynamics gives $\omega_n^2 e_{\mathrm{eq}}=q$, from which the equilibrium displacement is obtained as $e_{\mathrm{eq}}=q/\omega_n^2$. Since the roots of the homogeneous characteristic equation are $-\delta\pm\mathrm{j}\omega_d$, the general solution is
\begin{equation}
    e(\tau)=e_{\mathrm{eq}}+e^{-\delta\tau}
    \left[c_1\cos(\omega_d\tau)+c_2\sin(\omega_d\tau)\right],
    \label{eq:general_vibration_solution}
\end{equation}
where $c_1$ and $c_2$ are integration constants determined by the initial conditions. Evaluating \eqref{eq:general_vibration_solution} and its derivative at $\tau=0$ gives
\begin{equation}
    c_1=e_{\mathrm{in}}-e_{\mathrm{eq}},
    \qquad
    c_2=\frac{v_{\mathrm{in}}+\delta(e_{\mathrm{in}}-e_{\mathrm{eq}})}{\omega_d}.
    \label{eq:vibration_integration_constants}
\end{equation}

To simplify the subsequent state propagation, define
\begin{equation}
    \begin{aligned}
        C(\tau)
        &=e^{-\delta\tau}\left[
            \cos(\omega_d\tau)
            +\frac{\delta}{\omega_d}\sin(\omega_d\tau)
        \right],\\
        S(\tau)
        &=e^{-\delta\tau}\frac{\sin(\omega_d\tau)}{\omega_d},
    \end{aligned}
    \label{eq:vibration_transition_functions}
\end{equation}
 Substituting \eqref{eq:vibration_integration_constants} into \eqref{eq:general_vibration_solution} yields
\begin{equation}
    e(\tau)=e_{\mathrm{eq}}
    +(e_{\mathrm{in}}-e_{\mathrm{eq}})C(\tau)
    +v_{\mathrm{in}}S(\tau).
    \label{eq:phase_displacement_solution}
\end{equation}
Using $\delta^2+\omega_d^2=\omega_n^2$, the derivatives of the transition functions satisfy
\begin{equation}
    C'(\tau)=-\omega_n^2S(\tau),
    \qquad
    S'(\tau)=C(\tau)-2\delta S(\tau),
    \label{eq:transition_function_derivatives}
\end{equation}
Differentiating \eqref{eq:phase_displacement_solution} therefore gives
\begin{equation}
    \begin{aligned}
        \dot{e}(\tau)
        &=-\omega_n^2(e_{\mathrm{in}}-e_{\mathrm{eq}})S(\tau)\\
        &\quad+v_{\mathrm{in}}\left[C(\tau)-2\delta S(\tau)\right].
    \end{aligned}
    \label{eq:phase_velocity_solution}
\end{equation}
	
We next apply \eqref{eq:phase_displacement_solution} and \eqref{eq:phase_velocity_solution} to propagate the vibration state through the acceleration, constant-speed, and deceleration phases. The relative displacement and vibration velocity remain continuous at the phase boundaries.

During acceleration, the excitation is $q=-a_a$, giving an equilibrium displacement of $-a_a/\omega_n^2$. Starting from $e(0)=\dot{e}(0)=0$, the terminal state at $t=t_a$, denoted by $e_a=e(t_a)$ and $v_a=\dot{e}(t_a)$, is
\begin{equation}
    e_a=-\frac{a_a}{\omega_n^2}\left[1-C(t_a)\right],
    \qquad
    v_a=-a_aS(t_a).
    \label{eq:acceleration_terminal_state}
\end{equation}

During constant-speed motion, the excitation is zero, and the initial state is $(e_a,v_a)$. Let $e_c=e(t_a+t_c)$ and $v_c=\dot{e}(t_a+t_c)$ denote the terminal state of this phase. Propagating the initial state over the duration $t_c$ gives
\begin{equation}
    \begin{aligned}
        e_c&=C(t_c)e_a+S(t_c)v_a,\\
        v_c&=-\omega_n^2S(t_c)e_a
        +\left[C(t_c)-2\delta S(t_c)\right]v_a.
    \end{aligned}
    \label{eq:constant_speed_terminal_state}
\end{equation}
When the constant-speed phase is absent, $t_c=0$. Since $C(0)=1$ and $S(0)=0$, \eqref{eq:constant_speed_terminal_state} reduces to $e_c=e_a$ and $v_c=v_a$. Thus, the same state propagation applies to both triangular and trapezoidal velocity profiles.

During deceleration, the excitation is $q=a_d$, giving an equilibrium displacement of $a_d/\omega_n^2$. Starting from $(e_c,v_c)$ and propagating the state over the duration $t_d$, the relative displacement and vibration velocity when the carriage stops, denoted by $e_0=e(t_m)$ and $v_0=\dot{e}(t_m)$, are obtained as
\begin{equation}
    \begin{aligned}
        e_0&=C(t_d)e_c+S(t_d)v_c
        +\frac{a_d}{\omega_n^2}\left[1-C(t_d)\right],\\
        v_0&=-\omega_n^2S(t_d)e_c
        +\left[C(t_d)-2\delta S(t_d)\right]v_c
        +a_dS(t_d).
    \end{aligned}
    \label{eq:stopping_vibration_state}
\end{equation}
For a given motion profile, $e_0$ and $v_0$ are constants. In particular, $v_0$ represents the MA vibration velocity relative to the carriage and can be nonzero even though the carriage stops with $v(t_m)=0$.

After the carriage stops, it remains stationary and the excitation vanishes. Let $\theta=t-t_m\geq0$ denote the elapsed time since stopping, and define $e_{\mathrm{stop}}(\theta)=e(t_m+\theta)$. The subsequent free vibration satisfies $\ddot{e}_{\mathrm{stop}}(\theta)+2\delta\dot{e}_{\mathrm{stop}}(\theta)+\omega_n^2e_{\mathrm{stop}}(\theta)=0$, with initial conditions $e_{\mathrm{stop}}(0)=e_0$ and $\dot{e}_{\mathrm{stop}}(0)=v_0$. Hence, the post-stop vibration response is
\begin{equation}
    e_{\mathrm{stop}}(\theta)
    =e^{-\delta\theta}\left[
        e_0\cos(\omega_d\theta)
        +\frac{v_0+\delta e_0}{\omega_d}\sin(\omega_d\theta)
    \right].
    \label{eq:post_stop_vibration}
\end{equation}
	
To bound the post-stop vibration, define the initial envelope amplitude as
\begin{equation}
    A_0=\sqrt{
        e_0^2+
        \left(\frac{v_0+\delta e_0}{\omega_d}\right)^2
    }.
    \label{eq:initial_envelope_amplitude}
\end{equation}
The amplitude $A_0$ accounts for both the relative displacement and the relative vibration velocity when the carriage stops. Applying the Cauchy--Schwarz inequality to \eqref{eq:post_stop_vibration}, together with $\cos^2(\omega_d\theta)+\sin^2(\omega_d\theta)=1$, yields
\begin{equation}
    \begin{aligned}
        |e_{\mathrm{stop}}(\theta)|
        &\leq e^{-\delta\theta}
        \sqrt{
            e_0^2+
            \left(\frac{v_0+\delta e_0}{\omega_d}\right)^2
        }\\
        &=A_0e^{-\delta\theta},\qquad \theta\geq0.
    \end{aligned}
    \label{eq:vibration_envelope_bound}
\end{equation}
Thus, $A_0e^{-\delta\theta}$ provides an exponentially decaying upper bound on the magnitude of the residual displacement.

Let $\varepsilon_x>0$ denote the allowable relative displacement. The actual settling time, denoted by $t_s^{\star}$, is the earliest time after stopping such that $|e_{\mathrm{stop}}(\theta)|\leq\varepsilon_x$ for all $\theta\geq t_s^{\star}$. Since $\delta>0$, the envelope decreases monotonically. Therefore, a sufficient condition for a candidate waiting time $s\geq0$ to satisfy the displacement tolerance at all subsequent times is
\begin{equation}
    A_0e^{-\delta s}\leq\varepsilon_x.
    \label{eq:settling_envelope_condition}
\end{equation}
If $A_0\leq\varepsilon_x$, the envelope is already within the tolerance when the carriage stops, and no additional waiting is required. Otherwise, taking the natural logarithm of \eqref{eq:settling_envelope_condition} gives $\ln(A_0/\varepsilon_x)-\delta s\leq0$, or equivalently $s\geq\ln(A_0/\varepsilon_x)/\delta$. Hence, a conservative upper bound on the actual settling time is
\begin{equation}
    \overline{t}_s=
    \begin{cases}
        0, & A_0\leq\varepsilon_x,\\[1mm]
        \displaystyle\frac{1}{\delta}
        \ln\left(\frac{A_0}{\varepsilon_x}\right),
        & A_0>\varepsilon_x,
    \end{cases}
    \label{eq:settling_time_upper_bound}
\end{equation}
which guarantees $t_s^{\star}\leq\overline{t}_s$ and $|e_{\mathrm{stop}}(\theta)|\leq\varepsilon_x$ for all $\theta\geq\overline{t}_s$. In the subsequent optimization, we adopt $t_s=\overline{t}_s$ as the scheduled settling time. This bound is conservative because it requires the vibration envelope, rather than only the instantaneous displacement, to satisfy the tolerance.

\subsection{Problem Formulation}
We aim to maximize the system energy efficiency (EE) by jointly optimizing the motion variables $\mathbf{u}=[a_a,a_d,v_p]^T$ and the transmit power $P$. The initial and target positions are given, and hence $L>0$ is fixed. Let $T>0$ denote the channel coherence block duration. Using the movement time $t_m(\mathbf{u})$ and the scheduled settling time $t_s(\mathbf{u})=\overline{t}_s(\mathbf{u})$ derived above, the available data transmission time is $t_{\mathrm{tx}}(\mathbf{u})=T-t_m(\mathbf{u})-\overline{t}_s(\mathbf{u})$.

After settling, we approximate the channel coefficient by its value at the target position, $h(x_f)$. Let $g_f=|h(x_f)|^2>0$ denote the corresponding channel power gain, and let $B>0$ denote the communication bandwidth. The achievable rate during data transmission is
\begin{equation}
    R(P)=B\log_2\left(1+\frac{Pg_f}{\sigma^2}\right),
    \label{eq:achievable_rate}
\end{equation}
Let $R_{\min}>0$ denote the minimum required rate during the data transmission phase, and let $P_{\max}>0$ denote the maximum transmit power. Since $R(P)$ is strictly increasing in $P$, the requirement $R(P)\geq R_{\min}$ is equivalent to $P\geq P_{\min}$, where $P_{\min}$ is the minimum transmit power required to achieve $R_{\min}$. Combining this requirement with the transmit power budget yields
\begin{equation}
    P_{\min}\leq P\leq P_{\max},
    \qquad
    P_{\min}=\frac{\sigma^2}{g_f}
    \left(2^{R_{\min}/B}-1\right).
    \label{eq:feasible_power_interval}
\end{equation}
Since no data are transmitted during movement or settling, the number of information bits transmitted within one coherence block is $N_{\mathrm{bit}}(\mathbf{u},P)=t_{\mathrm{tx}}(\mathbf{u})R(P)$.

Let $P_h\geq0$ denote the constant power required to hold the carriage in position during settling and data transmission. The corresponding holding energy is $E_{\mathrm{hold}}=P_h[\overline{t}_s(\mathbf{u})+t_{\mathrm{tx}}(\mathbf{u})]$, while the communication transmission energy is $E_{\mathrm{tx}}=Pt_{\mathrm{tx}}(\mathbf{u})$. Under the adopted energy model, the total energy consumption within one coherence block is therefore
\begin{equation}
    \begin{aligned}
        E_{\mathrm{total}}(\mathbf{u},P)
        &=E_{\mathrm{mov}}(\mathbf{u})
        +P_h\bigl[\overline{t}_s(\mathbf{u})
        +t_{\mathrm{tx}}(\mathbf{u})\bigr]\\
        &\quad+Pt_{\mathrm{tx}}(\mathbf{u}).
    \end{aligned}
    \label{eq:coherence_block_energy}
\end{equation}
Accordingly, the EE, measured in bit/J, is defined as
\begin{equation}
    \mathrm{EE}(\mathbf{u},P)
    =\frac{t_{\mathrm{tx}}(\mathbf{u})R(P)}
    {E_{\mathrm{total}}(\mathbf{u},P)}.
    \label{eq:energy_efficiency}
\end{equation}

Let $a_{a,\max}>0$, $a_{d,\max}>0$, and $v_{\max}>0$ denote the maximum acceleration magnitude, deceleration magnitude, and speed, respectively. The EE maximization problem is formulated as
\begin{subequations}
    \label{prob:ee_maximization}
    \begin{align}
        \mathrm{(P0)}~\underset{\mathbf{u},P}{\max}\quad
        &\mathrm{EE}(\mathbf{u},P)
        \label{prob:ee_objective}\\
        \text{s.t.}\quad
        &0<a_a\leq a_{a,\max},
        \label{prob:acceleration_limit}\\
        &0<a_d\leq a_{d,\max},
        \label{prob:deceleration_limit}\\
        &0<v_p\leq v_{\max},
        \label{prob:speed_limit}\\
        &P_{\min}\leq P\leq P_{\max},
        \label{prob:power_limit}\\
        &\frac{v_p^2}{2a_a}+\frac{v_p^2}{2a_d}\leq L,
        \label{prob:movement_distance}\\
        &t_m(\mathbf{u})+\overline{t}_s(\mathbf{u})<T,
        \label{prob:positive_data_time}
    \end{align}
\end{subequations}
where \eqref{prob:acceleration_limit}--\eqref{prob:speed_limit} impose the motion limits, and \eqref{prob:power_limit} jointly enforces the minimum-rate requirement and the transmit power budget. Constraint \eqref{prob:movement_distance} ensures a nonnegative constant-speed duration, allowing both triangular and trapezoidal velocity profiles, while \eqref{prob:positive_data_time} guarantees a positive data transmission duration. Feasibility requires $P_{\min}\leq P_{\max}$ and the existence of a motion profile satisfying the motion, distance, and timing constraints.
Problem~\eqref{prob:ee_maximization} is generally nonconvex due to its nonconcave EE objective and the nonconvex timing constraint~\eqref{prob:positive_data_time}, both of which involve nonlinear coupling among the optimization variables, particularly the motion variables $\mathbf{u}$. Consequently, it cannot be solved directly using convex optimization tools such as CVX.

\section{Proposed Solution}

In this section, we propose an alternating optimization (AO) algorithm to obtain a suboptimal solution to problem~\eqref{prob:ee_maximization} by decomposing it into two subproblems and solving them alternately. First, the motion-design subproblem is reformulated as minimizing the noncommunication energy per unit transmission time. Since this equivalent objective is independent of the transmit power, the motion variables can be optimized first. To handle the remaining nonconvexity, we introduce an auxiliary settling-time variable and combine fractional programming with successive convex approximation (SCA), yielding a sequence of tractable convex subproblems. Subsequently, for the obtained motion profile, transmit-power optimization reduces to a scalar concave-over-affine fractional problem, whose globally optimal solution is derived in closed form using the Lambert $W$ function.
	
To facilitate the subsequent problem decomposition, we first rewrite the objective function of problem~\eqref{prob:ee_maximization} in a form that separates the roles of the motion variables and the transmit power.
Since the target position is fixed, the normalized channel gain $\gamma\triangleq g_f/\sigma^2$ is independent of the motion variables. Let $D(\mathbf{u})\triangleq T-t_m(\mathbf{u})-\overline{t}_s(\mathbf{u})$ denote the available data transmission time, which is positive by~\eqref{prob:positive_data_time}. The holding power $P_h$ is incurred throughout both settling and data transmission. Since these two phases together last $T-t_m(\mathbf{u})$, the holding energy is $E_{\mathrm{hold}}(\mathbf{u})=P_h[T-t_m(\mathbf{u})]$.
Let $N(\mathbf{u})\triangleq E_{\mathrm{mov}}(\mathbf{u})+P_h[T-t_m(\mathbf{u})]$ denote the sum of the movement and holding energies. We further define $Q(\mathbf{u})\triangleq N(\mathbf{u})/D(\mathbf{u})$ as the noncommunication energy per unit data transmission time. Dividing the numerator and denominator of the EE objective by $D(\mathbf{u})$ gives $\mathrm{EE}(\mathbf{u},P)=R(P)/[P+Q(\mathbf{u})]$. Thus, the motion variables enter the EE objective only through $Q(\mathbf{u})$.
With the original constraints retained, problem~\eqref{prob:ee_maximization} can be equivalently reformulated as
\begin{equation}
    \begin{aligned}
        \mathrm{(P0^{\prime})}\quad
        \underset{\mathbf{u},P}{\operatorname{max}}\quad
        &\frac{B\log_2(1+\gamma P)}{P+Q(\mathbf{u})} \\
        \text{s.t.}\quad
        &\eqref{prob:acceleration_limit}\text{--}\eqref{prob:positive_data_time}.
    \end{aligned}
    \label{prob:ee_reformulated}
\end{equation}

\subsection{Updating transmit power $P$}

For a fixed feasible motion profile $\bar{\mathbf{u}}$, let $\bar{Q}\triangleq Q(\bar{\mathbf{u}})$. The transmit-power subproblem of~\eqref{prob:ee_reformulated} is
\begin{equation}
	\mathrm{(P1)}\quad\max_{P_{\min} \leq P \leq P_{\max}}
    \frac{B\log_2(1+\gamma P)}{P+\bar{Q}}.
    \label{prob:tx_power_subproblem}
\end{equation}

Following~\cite{6213038}, we define $\widetilde{P}$ as the Lambert $W$ solution before enforcing the power bounds, given by $\widetilde{P}=\bigl[\exp\bigl(1+W_0((\gamma\bar{Q}-1)/\mathrm{e})\bigr)-1\bigr]/\gamma$. The globally optimal transmit power for the fixed motion profile is obtained by projecting $\widetilde{P}$ onto the feasible power interval in~\eqref{prob:power_limit}, yielding
\begin{equation}
    P^\star=\min\!\left\{P_{\max},\max\!\left\{P_{\min},\widetilde{P}\right\}\right\}.
    \label{eq:optimal_tx_power}
\end{equation}

\subsection{Updating motion variables $\mathbf{u}$}

For any fixed feasible transmit power $\bar{P}$, the achievable rate $R(\bar{P})$ is constant and satisfies $R(\bar{P})\geq R_{\min}>0$. Hence, the EE objective $R(\bar{P})/[\bar{P}+Q(\mathbf{u})]$ in~\eqref{prob:ee_reformulated} is strictly decreasing in $Q(\mathbf{u})$. The motion subproblem is therefore equivalent to
\begin{equation}
    \begin{aligned}
        \mathrm{(P2)}\quad \min_{\mathbf{u}}\quad &Q(\mathbf{u}) \\
        \text{s.t.}\quad
        &\eqref{prob:acceleration_limit}\text{--}\eqref{prob:speed_limit}, \\
        &\eqref{prob:movement_distance},\ \eqref{prob:positive_data_time}.
    \end{aligned}
    \label{prob:motion_subproblem}
\end{equation}
Since the objective and feasible set of~\eqref{prob:motion_subproblem} are independent of $\bar{P}$, a minimizer of $Q(\mathbf{u})$ maximizes EE for every feasible transmit power.

To make the movement time affine, define $\mathbf{z}=[z_1,z_2,z_3]^T$, where $z_1=t_a=v_p/a_a$, $z_2=t_d=v_p/a_d$, and $z_3=1/v_p$. For positive $z_1$, $z_2$, and $z_3$, the inverse mapping is $\mathbf{u}(\mathbf{z})=[1/(z_1z_3),1/(z_2z_3),1/z_3]^T$. The area under the velocity profile gives $L=v_p[t_c+(t_a+t_d)/2]$, from which $t_c=Lz_3-(z_1+z_2)/2$. Adding the three phase durations yields
\begin{equation}
    t_m(\mathbf{z})=Lz_3+\frac{z_1+z_2}{2}.
    \label{eq:affine_movement_time}
\end{equation}
The distance constraint~\eqref{prob:movement_distance}, which ensures $t_c\geq0$, becomes $z_1+z_2\leq2Lz_3$. Equality corresponds to a triangular velocity profile. Below, $N(\mathbf{z})$, $A_0(\mathbf{z})$, and $\overline{t}_s(\mathbf{z})$ denote the corresponding quantities evaluated at $\mathbf{u}(\mathbf{z})$.

Introduce an auxiliary settling time $s$ subject to $s\geq\overline{t}_s(\mathbf{z})$. Let $H(\mathbf{z})\triangleq A_0^2(\mathbf{z})$ denote the squared initial vibration envelope amplitude in~\eqref{eq:initial_envelope_amplitude}.

\begin{Lem}
    \label{lem:settling_epigraph}
    For $\delta>0$ and $\varepsilon_x>0$, the constraint $s\geq\overline{t}_s(\mathbf{z})$ is equivalent to
    \begin{equation}
        s\geq0,\qquad H(\mathbf{z})\leq\varepsilon_x^2\exp(2\delta s).
        \label{eq:settling_epigraph}
    \end{equation}
\end{Lem}
\begin{IEEEproof}
If $H(\mathbf{z})\leq\varepsilon_x^2$, then $A_0(\mathbf{z})\leq\varepsilon_x$ and~\eqref{eq:settling_time_upper_bound} gives $\overline{t}_s(\mathbf{z})=0$. For any $s\geq0$, we have $H(\mathbf{z})\leq\varepsilon_x^2\leq\varepsilon_x^2\exp(2\delta s)$, so both formulations reduce to $s\geq0$. If $H(\mathbf{z})>\varepsilon_x^2$, taking the natural logarithm of the second inequality in~\eqref{eq:settling_epigraph} gives $s\geq\ln[H(\mathbf{z})/\varepsilon_x^2]/(2\delta)$. This lower bound is positive and equals $\ln[A_0(\mathbf{z})/\varepsilon_x]/\delta=\overline{t}_s(\mathbf{z})$ by~\eqref{eq:settling_time_upper_bound}.
\end{IEEEproof}

Using the inverse mapping $\mathbf{u}(\mathbf{z})$ and Lemma~\ref{lem:settling_epigraph}, we obtain
\begin{equation}
    \begin{aligned}
        \mathrm{(P2^{\prime})}\quad \min_{\mathbf{z},s}\quad
        &\frac{N(\mathbf{z})}{T-t_m(\mathbf{z})-s} \\
        \text{s.t.}\quad
        &z_1z_3\geq 1/a_{a,\max},\quad z_2z_3\geq 1/a_{d,\max}, \\
        &z_3\geq 1/v_{\max},\quad z_1+z_2\leq2Lz_3, \\
        &\eqref{eq:settling_epigraph},~ t_m(\mathbf{z})+s<T.
    \end{aligned}
    \label{prob:motion_epigraph}
\end{equation}
For any feasible $(\mathbf{z},s)$, setting $s=\overline{t}_s(\mathbf{z})$ preserves feasibility and weakly increases the positive denominator. Since $N(\mathbf{z})\geq0$ is independent of $s$, this choice cannot increase the objective. Conversely, every feasible motion profile in~\eqref{prob:motion_subproblem} admits $s=\overline{t}_s(\mathbf{z})$, which recovers its original objective value $Q(\mathbf{u})$. The two formulations thus have the same optimal value, and the inequality $s\geq\overline{t}_s(\mathbf{z})$ is tight at any optimum with $N(\mathbf{z})>0$.
	
We apply the Dinkelbach transformation to the fractional objective in~\eqref{prob:motion_epigraph}. Let $D(\mathbf{z},s)\triangleq T-t_m(\mathbf{z})-s$, which is positive on the feasible set. At iteration $k$, given a feasible point $(\mathbf{z}^{(k)},s^{(k)})$, we set $\lambda_k=N(\mathbf{z}^{(k)})/D(\mathbf{z}^{(k)},s^{(k)})$. Since $D(\mathbf{z},s)>0$, any feasible point $(\mathbf{z},s)$ satisfies $N(\mathbf{z})/D(\mathbf{z},s)\leq\lambda_k$ if and only if $N(\mathbf{z})-\lambda_k D(\mathbf{z},s)\leq0$. The difference is zero at the current iterate, and a negative value indicates a strict decrease in the fractional objective. With $\lambda_k$ fixed, we therefore minimize the following difference over the feasible set of~\eqref{prob:motion_epigraph}:
\begin{equation}
    \begin{aligned}
        N(\mathbf{z})-\lambda_k D(\mathbf{z},s)
        &= E_{\mathrm{mov}}(\mathbf{z})
        +(\lambda_k-P_h)t_m(\mathbf{z}) \\
        &\quad +\lambda_k s+(P_h-\lambda_k)T.
    \end{aligned}
    \label{eq:dinkelbach_objective}
\end{equation}
By~\eqref{eq:affine_movement_time}, the last three terms in~\eqref{eq:dinkelbach_objective} are affine in $(\mathbf{z},s)$. At iteration $k$, we apply successive convex approximation (SCA) to
the movement energy in~\eqref{eq:dinkelbach_objective} and the settling
constraint in~\eqref{eq:settling_epigraph}. Let
$\Delta\mathbf{z}=\mathbf{z}-\mathbf{z}^{(k)}$ and define
$\mathcal{B}_k=\{\mathbf{z}:\|\Delta\mathbf{z}\|_2\leq r_k\}$ with
$0<r_k<\min_i z_i^{(k)}$. For a function $f$ with a Lipschitz-continuous
gradient on $\mathcal{B}_k$, we use the quadratic upper bound
\begin{equation}
    \begin{aligned}
        \widehat f_k(\mathbf{z})
        ={}&f(\mathbf{z}^{(k)})
        +\nabla f(\mathbf{z}^{(k)})^T\Delta\mathbf{z}\\
        &+\frac{M_{f,k}}{2}\|\Delta\mathbf{z}\|_2^2,
        \qquad \mathbf{z}\in\mathcal{B}_k,
    \end{aligned}
    \label{eq:sca_quadratic_upper_bound}
\end{equation}
where $M_{f,k}\geq0$ is a Lipschitz constant for $\nabla f$ on
$\mathcal{B}_k$. The bound is convex and matches the value and gradient
of $f$ at $\mathbf{z}^{(k)}$.

The only term in~\eqref{eq:dinkelbach_objective} that requires a convex
upper bound is $E_{\mathrm{mov}}(\mathbf{z})$. To obtain its derivatives
for $b>0$, we first substitute $v=v_p u$ into
\eqref{eq:deceleration_energy_integral}, where $u\in[0,1]$ is the
normalized speed. Using $v_p=1/z_3$ and $a_d=1/(z_2z_3)$ gives
$E_d^+=z_2J(c)/z_3^2$, with $c=F_cz_3-m_{\mathrm{eq}}/z_2$ and
$J(c)=\int_0^1 u[bu+c]_+\,\mathrm{d}u$. Define the lower integration
limit as $\vartheta(c)=\min\{1,\max\{0,-c/b\}\}$. Integrating over
$[\vartheta(c),1]$ yields
$J(c)=b[1-\vartheta(c)^3]/3+c[1-\vartheta(c)^2]/2$.

When $-b<c<0$, the integrand vanishes at the moving lower limit because
$b\vartheta(c)+c=0$. For $c<-b$ or $c>0$, the lower limit is constant.
Differentiating the integral and extending the result by continuity to
the thresholds gives $J'(c)=[1-\vartheta(c)^2]/2$. Differentiating again
gives $J''(c)=-c/b^2$ for $-b<c<0$ and $J''(c)=0$ for $c<-b$ or
$c\geq0$. At $c=-b$, $J'$ is continuous and its one-sided derivatives
are $0$ and $1/b$.

Substituting $E_d^+$ and the new motion variables into
\eqref{eq:total_movement_energy} gives
$E_{\mathrm{mov}}=F_cL+U/z_3+V/z_3^2$, where
$U=bL-F_cz_2/2$ and
$V=m_{\mathrm{eq}}/2-b(z_1/6+z_2/2)+z_2J(c)$.
Differentiating $c$ gives
$\nabla c=m_{\mathrm{eq}}\mathbf{e}_2/z_2^2+F_c\mathbf{e}_3$ and
$\nabla^2c=-2m_{\mathrm{eq}}\mathbf{e}_2\mathbf{e}_2^T/z_2^3$.
Applying the product and chain rules to $z_2J(c)$ yields
\begin{equation*}
    \begin{aligned}
        \nabla V
        &=-\frac{b}{6}\mathbf{e}_1
          +(J-b/2)\mathbf{e}_2+z_2J'\nabla c,\\
        \nabla^2 V
        &=J'\mathcal{S}(\mathbf{e}_2,\nabla c)\\
        &\quad+z_2\bigl[J''\nabla c\nabla c^T+J'\nabla^2c\bigr],
    \end{aligned}
\end{equation*}
where $J$, $J'$, and $J''$ are evaluated at $c$. Since
$\nabla U=-F_c\mathbf{e}_2/2$ and $\nabla^2U=\mathbf{0}$,
differentiating $U/z_3+V/z_3^2$ gives
\begin{equation*}
    \begin{aligned}
        \nabla E_{\mathrm{mov}}
        &=\frac{\nabla U}{z_3}+\frac{\nabla V}{z_3^2}
          -\left(\frac{U}{z_3^2}+\frac{2V}{z_3^3}\right)\mathbf{e}_3,\\
        \nabla^2 E_{\mathrm{mov}}
        &=\frac{\nabla^2V-\mathcal{S}(\nabla U,\mathbf{e}_3)}{z_3^2}
          -\frac{2\mathcal{S}(\nabla V,\mathbf{e}_3)}{z_3^3}\\
        &\quad+\left(\frac{2U}{z_3^3}+\frac{6V}{z_3^4}\right)
          \mathbf{e}_3\mathbf{e}_3^T.
    \end{aligned}
\end{equation*}

To compute $M_{E_{\mathrm{mov}},k}$, we bound each Hessian entry over
the box $\prod_{i=1}^3[z_i^{(k)}-r_k,z_i^{(k)}+r_k]$ containing
$\mathcal{B}_k$. For a function $f$, let $B_{ij}^{f,k}$ be the larger
absolute endpoint of the interval enclosing $[\nabla^2 f]_{ij}$,
obtained by interval evaluation of the derivative expressions over
this box. For $E_{\mathrm{mov}}$, the intervals for $J$ and $J'$
follow from their monotonicity, and $0\leq J''\leq 1/b$ covers the
curvature on both sides of $c=-b$. We set
\begin{equation}
    M_{f,k}=
    \left[\sum_{i=1}^{3}\sum_{j=1}^{3}
    \bigl(B_{ij}^{f,k}\bigr)^2\right]^{1/2}.
    \label{eq:sca_curvature_coefficient}
\end{equation}
This choice gives $\|\nabla^2 f\|_2\leq\|\nabla^2 f\|_F\leq M_{f,k}$
wherever the Hessian exists. Because $\nabla E_{\mathrm{mov}}$ is
continuous across the deceleration threshold, integrating the
Hessian along the smooth portions of a segment in $\mathcal B_k$
gives a Lipschitz bound on the gradient. Integrating the gradient
along the segment from $\mathbf z^{(k)}$ to $\mathbf z$ then bounds
the first-order Taylor remainder by
$M_{f,k}\|\Delta\mathbf z\|_2^2/2$. Substituting
$f=E_{\mathrm{mov}}$ into~\eqref{eq:sca_quadratic_upper_bound} with
this coefficient gives $\widehat E_{\mathrm{mov},k}$.


For the settling constraint, we construct the quadratic upper bound on
$H(\mathbf z)$ from the vibration state at the end of deceleration.
Define $\varrho=e+\mathrm{j}(\dot e+\delta e)/\omega_d$. For a constant
excitation $q$, the vibration dynamics give
$\dot\varrho=\nu\varrho+\mathrm{j}q/\omega_d$, where
$\nu=-\delta-\mathrm{j}\omega_d$. The equilibrium state is $\chi q$,
where $\chi=(1+\mathrm{j}\delta/\omega_d)/\omega_n^2$. Hence, over a
phase of duration $\tau$, the state evolves from $\varrho_{\mathrm{in}}$
to $\chi q+(\varrho_{\mathrm{in}}-\chi q)\exp(\nu\tau)$. Applying this
update successively with excitations $-a_a$, $0$, and $a_d$, starting
from $\varrho=0$, gives
\begin{equation}
    \begin{aligned}
        \varrho_0=\chi\bigl\{
        &a_a[\exp(\nu t_m)-\exp(\nu(t_c+t_d))]\\
        &+a_d[1-\exp(\nu t_d)]\bigr\}.
    \end{aligned}
    \label{eq:sca_complex_stopping_state}
\end{equation}
By~\eqref{eq:initial_envelope_amplitude}, $H=|\varrho_0|^2$.

To differentiate $\varrho_0$ with respect to $\mathbf z$, define
$G_i(\mathbf z;\mathbf v)=\exp(\nu\mathbf v^T\mathbf z)/(z_i z_3)$
for $i\in\{1,2\}$. Let
$\mathbf v_m=[1/2,1/2,L]^T$ and
$\mathbf v_{cd}=[-1/2,1/2,L]^T$, so that
$t_m=\mathbf v_m^T\mathbf z$ and $t_c+t_d=\mathbf v_{cd}^T\mathbf z$.
The four terms in~\eqref{eq:sca_complex_stopping_state} correspond,
in order, to $(i,\mathbf v)=(1,\mathbf v_m)$,
$(1,\mathbf v_{cd})$, $(2,\mathbf 0)$, and $(2,\mathbf e_2)$.
Differentiating the exponential and reciprocal factors gives
\begin{equation*}
    \begin{aligned}
        \nabla G_i&=G_i\mathbf w_i,\\
        \nabla^2 G_i
        &=G_i\left(
          \mathbf w_i\mathbf w_i^T
          +\frac{\mathbf e_i\mathbf e_i^T}{z_i^2}
          +\frac{\mathbf e_3\mathbf e_3^T}{z_3^2}
          \right),
    \end{aligned}
\end{equation*}
where $\mathbf w_i=\nu\mathbf v-\mathbf e_i/z_i-\mathbf e_3/z_3$.
Combining the four derivatives with the coefficients in
\eqref{eq:sca_complex_stopping_state} gives $\nabla\varrho_0$ and
$\nabla^2\varrho_0$. The product rule applied to
$H=\varrho_0\varrho_0^{*}$ yields
\begin{equation*}
    \begin{aligned}
        \nabla H
        &=2\operatorname{Re}\{\varrho_0^{*}\nabla\varrho_0\},\\
        \nabla^2 H
        &=2\operatorname{Re}\bigl\{
            \varrho_0^{*}\nabla^2\varrho_0
            +(\nabla\varrho_0)(\nabla\varrho_0)^{\mathrm H}
          \bigr\},
    \end{aligned}
\end{equation*}
We bound the
entries of $\nabla^2 H$ over the same box and compute $M_{H,k}$
using~\eqref{eq:sca_curvature_coefficient}. Substituting $f=H$ and
$M_{f,k}=M_{H,k}$ into~\eqref{eq:sca_quadratic_upper_bound} gives
$\widehat H_k(\mathbf z)$.

The right-hand side of the settling constraint is the convex function
$\varepsilon_x^2\exp(2\delta s)$. Its tangent at $s^{(k)}$ gives
the affine lower bound
$\ell_k(s)=\varepsilon_x^2\exp(2\delta s^{(k)})
[1+2\delta(s-s^{(k)})]$. We therefore impose
\begin{equation}
    \widehat H_k(\mathbf z)\leq\ell_k(s),\qquad
    s\geq0,\qquad \|\Delta\mathbf z\|_2\leq r_k.
    \label{eq:sca_settling_constraint}
\end{equation}
The radius constraint keeps $\mathbf z$ in $\mathcal B_k$, where
both quadratic upper bounds hold. Within this neighborhood,
$H(\mathbf z)\leq\widehat H_k(\mathbf z)\leq\ell_k(s)
\leq\varepsilon_x^2\exp(2\delta s)$, so the convex constraint
preserves feasibility with respect to~\eqref{eq:settling_epigraph}.
The two bounds in the settling constraint are exact at the current
iterate, which remains feasible for the convex subproblem.

Since $z_3\geq1/v_{\max}>0$, the acceleration and deceleration
constraints in~\eqref{prob:motion_epigraph} can be written as
$z_1\geq1/(a_{a,\max}z_3)$ and $z_2\geq1/(a_{d,\max}z_3)$.
Both are convex epigraph constraints of scaled reciprocal functions.
The timing condition $D(\mathbf z,s)>0$ also defines a convex set
because $D(\mathbf z,s)=T-t_m(\mathbf z)-s$ is affine
by~\eqref{eq:affine_movement_time}.

Replacing $E_{\mathrm{mov}}(\mathbf{z})$ in~\eqref{eq:dinkelbach_objective}
with its convex upper bound and imposing~\eqref{eq:sca_settling_constraint}
yields the following subproblem at iteration $k$:
\begin{equation}
    \begin{aligned}
        \mathrm{(P3)}\quad \min_{\mathbf{z},s}\quad
        &\widehat E_{\mathrm{mov},k}(\mathbf{z})
         +(\lambda_k-P_h)t_m(\mathbf{z}) \\
        &\quad+\lambda_k s+(P_h-\lambda_k)T \\
        \text{s.t.}\quad
        &z_1\geq \frac{1}{a_{a,\max}z_3},\quad
         z_2\geq \frac{1}{a_{d,\max}z_3},\\
        &z_3\geq \frac{1}{v_{\max}},\quad
         z_1+z_2\leq 2Lz_3,\\
        &s\geq 0,\quad \widehat H_k(\mathbf{z})\leq\ell_k(s),\\
        &D(\mathbf{z},s)>0,\\
        &\|\mathbf{z}-\mathbf{z}^{(k)}\|_2\leq r_k.
    \end{aligned}
    \label{prob:convex_motion_subproblem}
\end{equation}
Problem~\eqref{prob:convex_motion_subproblem} is convex and can be
solved using a convex optimization solver such as CVX. The complete AO algorithm is summarized
in Algorithm~\ref{alg:SCA_P3}.
	
\begin{algorithm}[t]
    \caption{Alternating Optimization of MA Motion and Transmit Power}
    \label{alg:SCA_P3}
    \begin{algorithmic}[1]
        \STATE \textbf{Initialization.} Choose a feasible motion profile
        $\mathbf{u}^{(0)}$ and map it to $\mathbf{z}^{(0)}$.
        Set $s^{(0)}=\overline{t}_s(\mathbf{z}^{(0)})$ and $k=0$.
        \STATE Set the stopping tolerance $\epsilon_Q>0$, the iteration
        limit $K_{\max}\geq1$, and the maximum step radius $r_{\max}>0$.
        \STATE Compute $\lambda_0=N(\mathbf{z}^{(0)})/
        D(\mathbf{z}^{(0)},s^{(0)})$ and obtain $P^{(0)}$
        from~\eqref{eq:optimal_tx_power} with $\bar{Q}=\lambda_0$.

        \WHILE{$k<K_{\max}$}
            \STATE Set $r_k=\min\{r_{\max},\tfrac{1}{2}
            \min_{i\in\{1,2,3\}} z_i^{(k)}\}$.
            \STATE Compute the curvature bounds
            using~\eqref{eq:sca_curvature_coefficient} and construct
            $\widehat E_{\mathrm{mov},k}$, $\widehat H_k$, and $\ell_k$
            at the current iterate.
            \STATE Solve~\eqref{prob:convex_motion_subproblem} with
            $\lambda_k$ fixed to obtain the updated motion variables
            $\mathbf{z}^{(k+1)}$.
            \STATE Set $s^{(k+1)}=\overline{t}_s(\mathbf{z}^{(k+1)})$
            using~\eqref{eq:settling_time_upper_bound}.
            \STATE Compute $\lambda_{k+1}=N(\mathbf{z}^{(k+1)})/
            D(\mathbf{z}^{(k+1)},s^{(k+1)})$.
            \STATE Update $P^{(k+1)}$ using~\eqref{eq:optimal_tx_power}
            with $\bar{Q}=\lambda_{k+1}$.
            \STATE Set $k\gets k+1$.
            \IF{$|\lambda_k-\lambda_{k-1}|\leq\epsilon_Q$}
                \STATE \textbf{break}
            \ENDIF
        \ENDWHILE

        \STATE \textbf{Output.} Return
        $\mathbf{u}^{\star}=\mathbf{u}(\mathbf{z}^{(k)})$ and
        $P^{\star}=P^{(k)}$.
    \end{algorithmic}
\end{algorithm}

\subsection{Convergence Analysis}

Let $\widehat F_k(\mathbf z,s)$ denote the surrogate objective
in~\eqref{prob:convex_motion_subproblem}, and let
$\widetilde s^{(k+1)}$ denote the settling variable returned by that
subproblem. The current iterate is feasible and satisfies
$\widehat F_k(\mathbf z^{(k)},s^{(k)})=0$. Since the surrogate upper-bounds
the Dinkelbach objective and the settling-time update gives
$s^{(k+1)}\leq\widetilde s^{(k+1)}$, an optimal solution of the subproblem
satisfies
        $N(\mathbf z^{(k+1)})
        -\lambda_k D(\mathbf z^{(k+1)},s^{(k+1)})
        \leq
        \widehat F_k(\mathbf z^{(k+1)},\widetilde s^{(k+1)})
        \leq 0.$
Since $D(\mathbf z^{(k+1)},s^{(k+1)})>0$, this inequality gives
$\lambda_{k+1}\leq\lambda_k$. With
$s^{(k)}=\overline t_s(\mathbf z^{(k)})$, we have
$\lambda_k=Q(\mathbf u^{(k)})$. Thus, the motion update cannot decrease
the EE at fixed transmit power. The optimal power update
in~\eqref{eq:optimal_tx_power} can only increase or preserve the EE.
The EE sequence generated by Algorithm~\ref{alg:SCA_P3} is therefore
nondecreasing and converges because it is upper-bounded by
$R(P_{\max})/P_{\min}$.

\subsection{Complexity Analysis}

Each iteration of Algorithm~\ref{alg:SCA_P3} evaluates the curvature
bounds using two $3\times3$ Hessian matrices, solves the convex
motion subproblem~\eqref{prob:convex_motion_subproblem}, and updates
the transmit power using one scalar Lambert $W$ evaluation. The
motion subproblem has four decision variables and admits a
second-order cone representation of fixed size. For a given
feasible initialization and fixed numerical precision, the total
complexity is $\mathcal O\!\left(K(1+I_{\mathrm{IP}})\right)$, where
$K\leq K_{\max}$ is the number of iterations of
Algorithm~\ref{alg:SCA_P3}, and $I_{\mathrm{IP}}$ is the maximum number
of interior-point iterations per motion subproblem solve.

	\section{Sufficient Condition for Zero Settling Time}
	As discussed above, mechanical settling is a practical consideration in
motor-driven MA systems. Accounting for settling introduces a
trajectory-dependent term into the timing constraint
in~\eqref{prob:positive_data_time}, which is generally nonconvex, and
further couples the motion variables in the EE objective. It also
increases the computational cost per SCA iteration. In particular,
constructing the convex approximation of the settling constraint
requires evaluating the residual vibration at the current iterate,
computing the gradient of the squared vibration envelope $H$, and
bounding its curvature over the current neighborhood to obtain
$M_{H,k}$. In this section, we successively upper-bound the residual
vibration amplitude to derive a sufficient condition under which the
vibration displacement remains within the prescribed tolerance from
the instant the carriage stops. Under this condition, the settling
phase can be omitted from the system model.
	
\begin{Lem}
    \label{lem:zero_settling_time}
    Suppose that $e(0)=\dot e(0)=0$. Define $a_\circ=v_{\max}^2/(2L)$ and
    $\mathcal R(a)=\max\{0,L/v_{\max}-v_{\max}/(2a)\}$ for $a>0$. Let
    $M_a=\max\{\min\{a_{a,\max},a_\circ\},
    a_{a,\max}\exp[-\delta\mathcal R(a_{a,\max})]\}$.
    If
    \begin{equation}
        \frac{2(M_a+a_{d,\max})}{\omega_n\omega_d}\leq\varepsilon_x,
        \label{eq:zero_settling_condition}
    \end{equation}
    then every velocity profile that covers distance $L$ and satisfies
    \eqref{prob:acceleration_limit}--\eqref{prob:speed_limit} and
    \eqref{prob:movement_distance} has $\overline t_s=t_s^\star=0$.
    This result applies to both triangular and trapezoidal profiles.
    \end{Lem}
    
    \begin{IEEEproof}
    Using $t_m=t_a+t_c+t_d$, we factor the acceleration term
    in~\eqref{eq:sca_complex_stopping_state} to obtain
    \begin{equation}
    \begin{aligned}
        \varrho_0={}&-\chi a_a(1-e^{\nu t_a})e^{\nu(t_c+t_d)}
                 +\chi a_d(1-e^{\nu t_d}).
    \end{aligned}
    \end{equation}
    The first term is the acceleration-induced vibration that remains after
    the constant-speed and deceleration phases. The second term is generated
    during deceleration. The triangle inequality bounds $A_0=|\varrho_0|$ by
    the sum of their magnitudes. Applying the triangle inequality again to
    each factor $1-e^{\nu t}$ gives $|1-e^{\nu t}|\leq1+e^{-\delta t}$,
    since $\operatorname{Re}(\nu)=-\delta$. Hence,
    \begin{equation}
    \begin{aligned}
        A_0
        &\leq |\chi|\bigl[a_a(1+e^{-\delta t_a})e^{-\delta(t_c+t_d)}
                         +a_d(1+e^{-\delta t_d})\bigr]\\
        &\leq 2|\chi|\bigl[a_a e^{-\delta(t_c+t_d)}+a_{d,\max}\bigr],
        \label{eq:phase_independent_residual_bound}
    \end{aligned}
    \end{equation}
    where the last step uses $e^{-\delta t_a}\leq1$,
    $e^{-\delta t_d}\leq1$, and $a_d\leq a_{d,\max}$.
    
    The acceleration phase covers $v_p^2/(2a_a)\leq v_{\max}^2/(2a_a)$.
    The remaining distance is traveled at a speed of at most $v_{\max}$.
    Thus, $v_{\max}(t_c+t_d)\geq L-v_p^2/(2a_a)
    \geq L-v_{\max}^2/(2a_a)$. Dividing by $v_{\max}$ and using
    $t_c+t_d\geq0$ gives $t_c+t_d\geq\mathcal R(a_a)$. Because
    $\delta>0$, this yields $a_a e^{-\delta(t_c+t_d)}
    \leq a_a e^{-\delta\mathcal R(a_a)}$.
    
    To bound the latter term uniformly, let $g(a)=a e^{-\delta\mathcal R(a)}$.
    For $0<a\leq a_\circ$, we have $g(a)=a$. For $a>a_\circ$,
    $\mathcal R(a)=L/v_{\max}-v_{\max}/(2a)$, so
    $g'(a)/g(a)=(a-\delta v_{\max}/2)/a^2$.
    On this branch, the derivative can only change sign from negative to
    positive. Its maximum over the portion of $[a_\circ,a_{a,\max}]$
    in the admissible interval is therefore attained at an endpoint.
    Combining the two cases gives
    $\max_{0<a\leq a_{a,\max}}g(a)=M_a$.
    
    Finally, $\delta^2+\omega_d^2=\omega_n^2$ gives
    $|\chi|=\sqrt{1+\delta^2/\omega_d^2}/\omega_n^2
    =1/(\omega_n\omega_d)$. Substituting $g(a_a)\leq M_a$ into
    \eqref{eq:phase_independent_residual_bound} then gives
    $A_0\leq 2(M_a+a_{d,\max})/(\omega_n\omega_d)\leq\varepsilon_x$.
    By~\eqref{eq:vibration_envelope_bound}, the displacement remains
    within tolerance for all $\theta\geq0$, which implies
    $\overline t_s=t_s^\star=0$.
    \end{IEEEproof}
	
	Condition~\eqref{eq:zero_settling_condition} holds independently of the
phase relation between the acceleration- and deceleration-induced
responses. The acceleration limit determines the range over which $M_a$
is evaluated. For a given acceleration, a longer travel distance or a
lower speed limit increases the lower bound $\mathcal R(a)$ whenever
the remaining-distance bound is positive. This gives the vibration
generated during acceleration more time to decay at rate $\delta$.
The deceleration limit $a_{d,\max}$ directly bounds the excitation
applied up to the stopping instant. Sustained deceleration shifts the
relative equilibrium by $a_d/\omega_n^2$, so this contribution cannot
be controlled through additional decay time alone. The factor
$1/(\omega_n\omega_d)$ sets the amplitude scale. Since changing the
damping ratio affects both $\delta$ and $\omega_d$, its effect on
the sufficient condition should be assessed through both quantities.

When~\eqref{eq:zero_settling_condition} already holds for the given
system parameters, setting $\overline t_s=0$ preserves the feasible set
and the optimal EE. It also eliminates the auxiliary variable $s$ and
the per-iteration construction of the convex settling constraint.
Enforcing the sufficient condition in a system that does not already
satisfy it may require changes to the mounting structure or tighter
motion limits. For fixed hardware, restricting the design to profiles
with zero settling time can exclude high-EE profiles that benefit from
a short waiting period. Tighter motion limits can also lengthen the
minimum movement time, while hardware changes can alter movement
energy if they affect the equivalent mass or carriage resistance.
Consequently, designing the system for zero settling time can simplify
optimization while yielding a lower achievable EE.

\raggedbottom
\captionsetup[subfloat]{farskip=0pt,nearskip=0pt,captionskip=2pt}
\setlength{\textfloatsep}{9pt plus 2pt minus 2pt}
\setlength{\floatsep}{8pt plus 2pt minus 2pt}
\setlength{\dbltextfloatsep}{9pt plus 2pt minus 2pt}
\setlength{\dblfloatsep}{8pt plus 2pt minus 2pt}
\renewcommand{\topfraction}{0.95}
\renewcommand{\dbltopfraction}{0.95}
\renewcommand{\textfraction}{0.05}
\setcounter{topnumber}{3}
\setcounter{dbltopnumber}{3}
\section{Numerical Results}
\label{result}
In this section, we present the performance analysis results for the MA system with settling time and provide several insights. Unless otherwise specified, all simulations use the following baseline
parameters. The movement distance and channel coherence time are
$L=30\,\mathrm{mm}$ and $T=1.3\,\mathrm{s}$, respectively. The equivalent
moving mass is $m_{\mathrm{eq}}=0.1\,\mathrm{kg}$, the Coulomb friction
force is $F_c=0.05\,\mathrm{N}$, and the viscous resistance coefficient
is $b=0.2\,\mathrm{N\,s/m}$. The acceleration and deceleration limits
are $a_{a,\max}=a_{d,\max}=2.5\,\mathrm{m/s^2}$, and the speed limit is
$v_{\max}=0.60\,\mathrm{m/s}$. The natural frequency and damping ratio
of the dominant vibration mode are $f_n=10\,\mathrm{Hz}$ and
$\zeta=0.04$, respectively. The displacement tolerance is
$\varepsilon_x=50\,\mu\mathrm{m}$. The holding power is
$P_h=0.5\,\mathrm{W}$, and the coefficient of the optional
force-dependent energy loss is set to $k_F=0$. In \eqref{eq:rician_field_response_channel}, 
the path gains $\alpha_\ell$ are modeled as $\alpha_1=\sqrt{\frac{\beta K_{\mathrm R}}{K_{\mathrm R}+1}}e^{\mathrm{j}\psi_1}$ and $\alpha_\ell\overset{}{\sim}\mathcal{CN}\left(0,\frac{\beta}{(K_{\mathrm R}+1)(N_p-1)}\right)$ for $\ell=2,\ldots,N_p$, where $\beta=K_0^{\mathrm{(lin)}}(d/d_0)^{-\eta}$ is the average channel power gain, $K_0^{\mathrm{(lin)}}=0.1$ is the average channel power gain at reference distance, $d$ is the distance between BS and user, $d_0=1$m is the reference distance, $\eta=2.5$ is the path-loss exponent and $K_{\mathrm R}=10$ is the Rician factor. The azimuth angles are independently distributed as $\psi_{\ell}\sim\mathcal{U}(0,2\pi)$, $\ell=1,\ldots,N_p$. The noise power $\sigma^2$ is set to $-90$dBm.

\begin{figure}[!t]
    \centering
    \includegraphics[width=0.86\columnwidth]{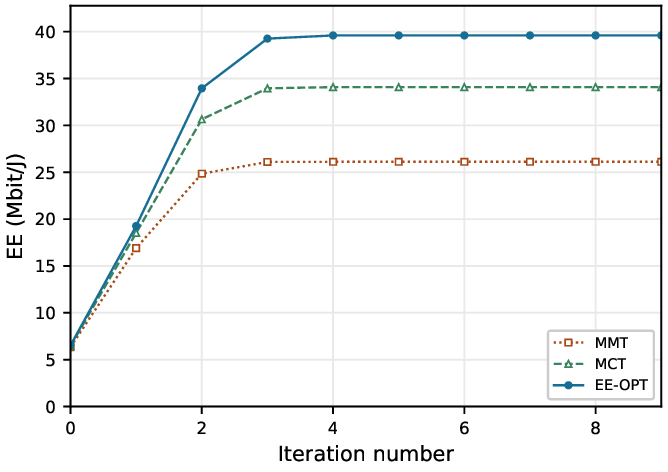}
    \caption{Convergence behavior of three schemes.}
    \label{fig:algorithm_convergence}
\end{figure}

In selected simulations, we compare the proposed EE-optimal (EE-OPT)
scheme with two baselines. Minimum movement time (MMT) minimizes $t_m$,
and minimum communication readiness time (MCT) minimizes $t_m+t_s$.
The MMT trajectory and the MCT trajectory
is computed using multistart Sequential Least Squares Programming
(SLSQP)~\cite{kraft1988slsqp,ugray2007scatter}. Fig.~\ref{fig:algorithm_convergence} shows the convergence curves of transmit-power optimization for the three schemes. All three curves converge within a few iterations, with EE-OPT achieving the highest EE.

\begin{figure}[!t]
    \centering
    \subfloat[]{%
        \includegraphics[width=0.80\columnwidth]{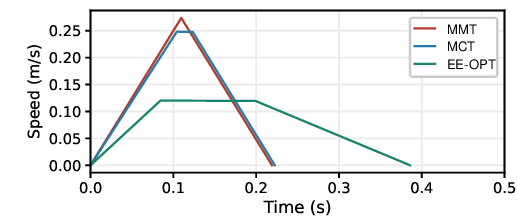}%
        \label{fig:ma_speed_profiles}}\par
    \subfloat[]{%
        \includegraphics[width=0.80\columnwidth,trim=0 0.38in 0 0.09in,clip]{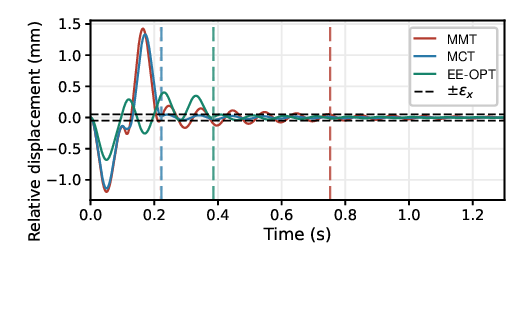}%
        \label{fig:ma_relative_displacement}}\par
    \subfloat[]{%
        \includegraphics[width=0.80\columnwidth,trim=0 0 0 0.09in,clip]{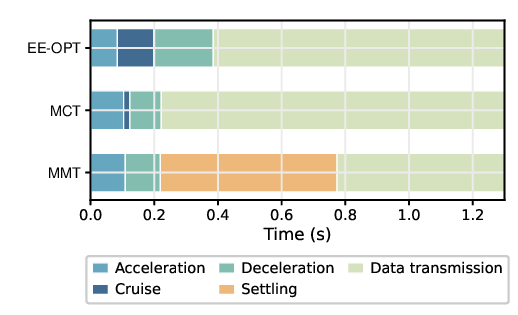}%
        \label{fig:ma_time_allocation}}
    \caption{Comparison of the three schemes in terms of (a) speed profiles,
        (b) relative displacement, and (c) time allocation within a coherence block.}
    \label{fig:ma_vibration_and_time_allocation}
\end{figure}

\begin{figure}[!t]
    \centering
    \includegraphics[width=0.86\columnwidth]{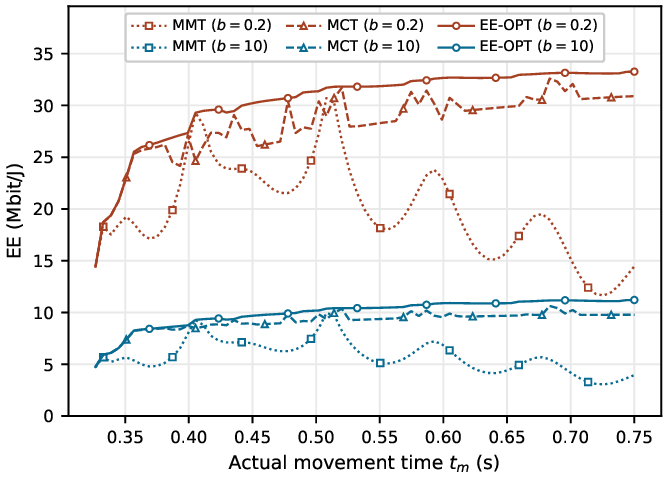}
    \caption{EE versus actual movement time $\mathrm{t_m}$}
    \label{fig:movement_time_vs_ee}
\end{figure}

\begin{figure*}[!t]
    \centering
    \subfloat[]{%
        \includegraphics[width=0.405\textwidth]{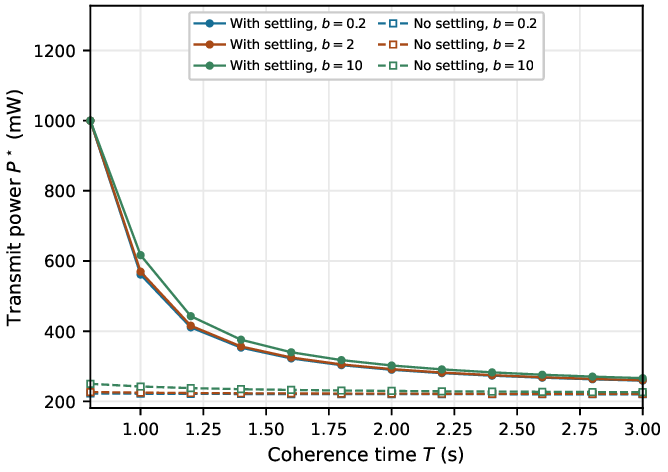}%
        \label{fig:tx_power_fixed_motion}}\hspace{0.02\textwidth}
    \subfloat[]{%
        \includegraphics[width=0.405\textwidth]{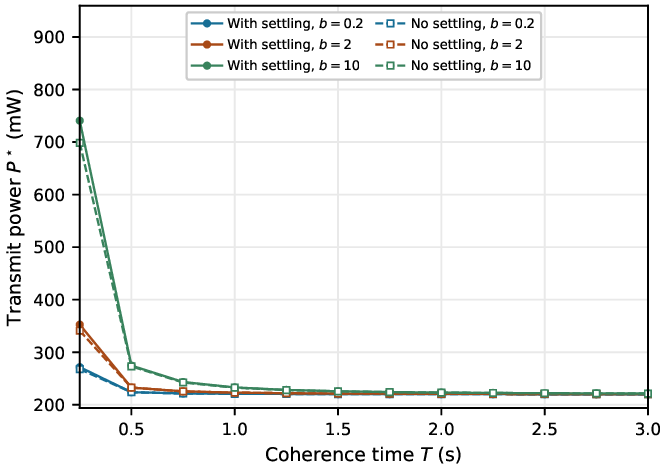}%
        \label{fig:tx_power_joint_motion}}
    \caption{EE-optimal transmit power versus coherence time.
        (a) A fixed minimum-movement-time trajectory.
        (b) Joint motion and transmit-power optimization.
        }
    \label{fig:settling_effect_on_transmit_power}
\end{figure*}

\begin{figure}[!t]
    \centering
    \includegraphics[width=0.86\columnwidth]{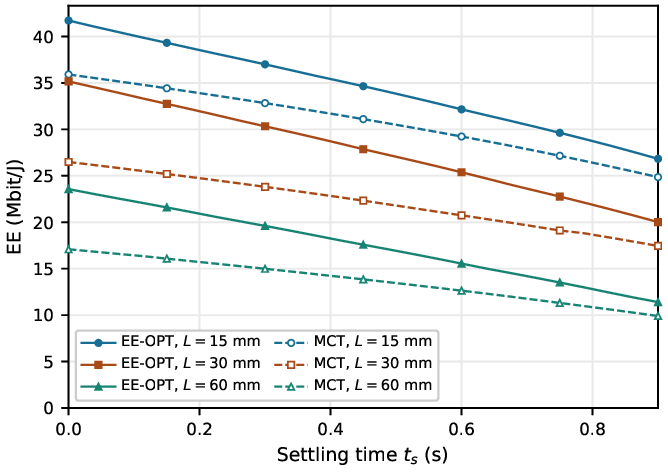}
    \caption{EE versus settling time $\mathrm{t_s}$. }
    \label{fig:settling_time_vs_ee}
\end{figure}

\begin{figure*}[!t]
    \centering
    \subfloat[]{%
        \includegraphics[width=0.405\textwidth]{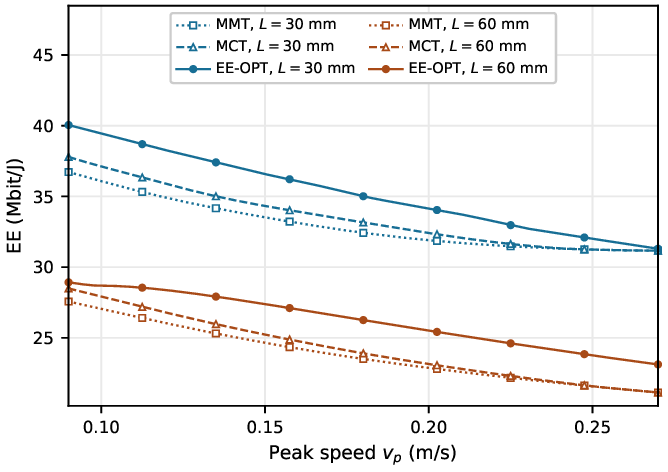}%
        \label{fig:ee_vs_peak_speed}}\hspace{0.02\textwidth}
    \subfloat[]{%
        \includegraphics[width=0.405\textwidth]{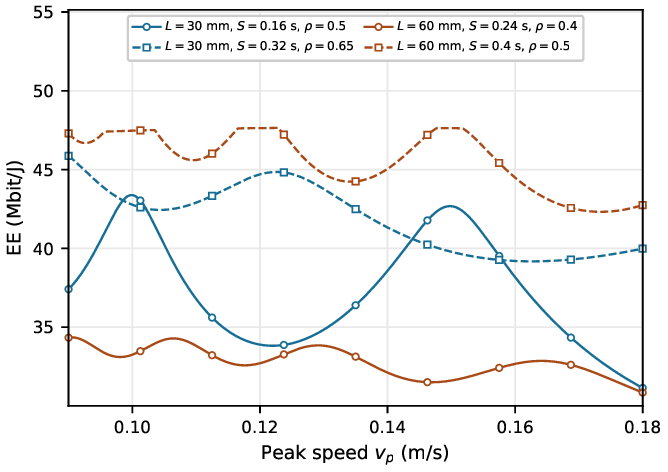}%
        \label{fig:ee_vs_peak_speed_fixed}}
    \caption{EE versus peak speed. (a) MMT, MCT, and EE-OPT with the remaining
        motion variables reoptimized at each peak speed. (b) Four parameter
        sets with $S=t_a+t_d$, $L$, and $\rho$ fixed along each curve. }
    \label{fig:peak_speed_scheme_comparison}
\end{figure*}


\begin{figure*}[!t]
    \centering
    \subfloat[]{%
        \includegraphics[width=0.405\textwidth]{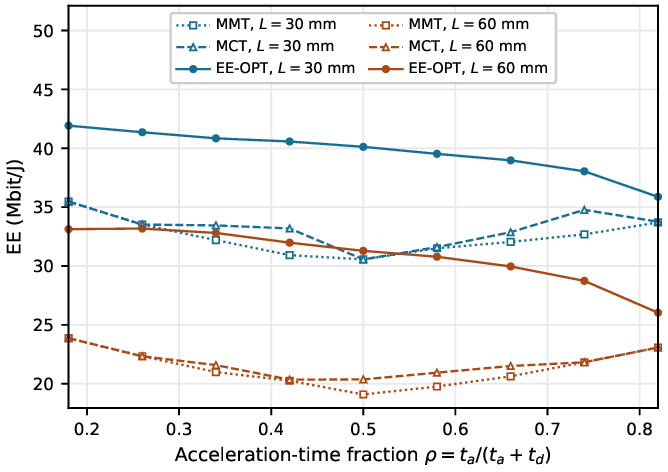}%
        \label{fig:ee_vs_acceleration_fraction}}\hspace{0.02\textwidth}
    \subfloat[]{%
        \includegraphics[width=0.405\textwidth]{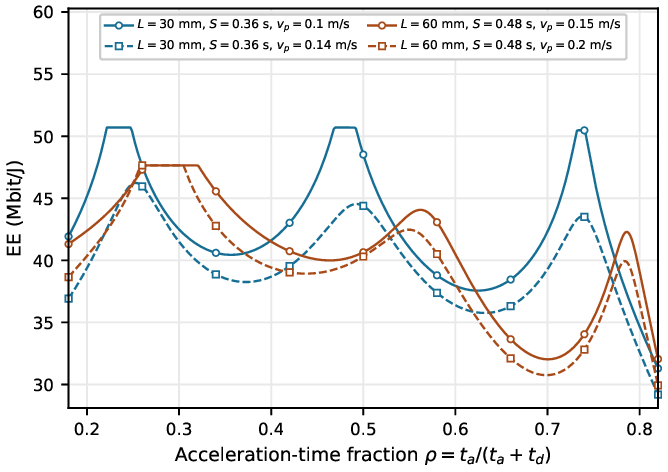}%
        \label{fig:ee_vs_acceleration_fraction_fixed}}
    \caption{EE versus the acceleration-time fraction $\rho$. (a) MMT, MCT,
        and EE-OPT with the remaining motion variables reoptimized at each
        $\rho$. (b) $\rho$ is optimized with the other motion variables fixed.}
    \label{fig:acceleration_fraction_scheme_comparison}
\end{figure*}

\begin{figure}[!t]
    \centering
    \includegraphics[width=0.86\columnwidth]{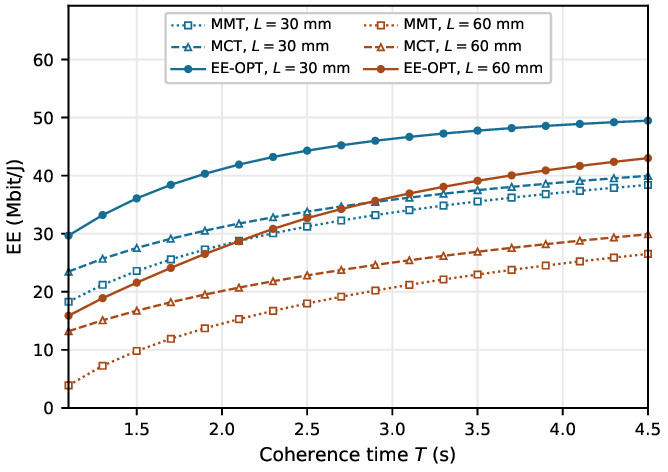}
    \caption{EE versus coherence time $T$}
    \label{fig:coherence_time_vs_ee}
\end{figure}


\begin{figure}[!t]
    \centering
    \includegraphics[width=0.86\columnwidth]{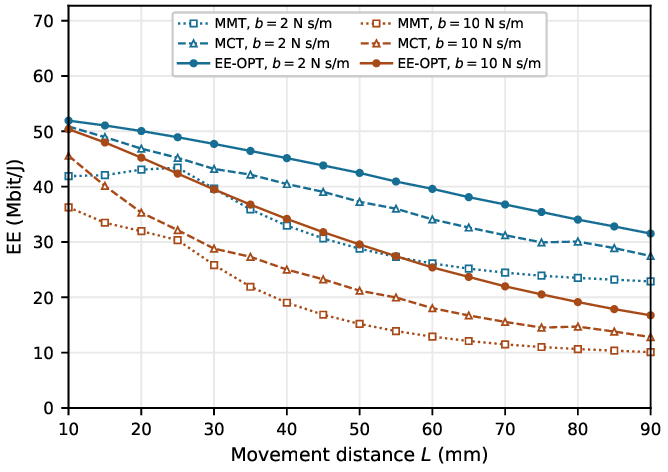}
    \caption{EE versus movement distance $L$.}
    \label{fig:movement_distance_vs_ee}
\end{figure}


Fig.~\ref{fig:ma_vibration_and_time_allocation} shows that a shorter
movement time can lead to a later start of data transmission when the
settling time is taken into account. In particular, MCT starts
transmitting earlier than MMT despite taking longer to complete
its motion. The vertical dashed lines in the figure indicate the respective 
time instants at which the vibrations under the three schemes 
first decay to within the tolerance limits. Fig.~\ref{fig:ma_speed_profiles} shows the speed profiles of the three
schemes. To minimize the movement time, MMT uses the maximum allowable
acceleration and deceleration, resulting in a triangular speed profile
over the prescribed distance. MCT uses a lower peak speed and a
short constant-speed phase, which help reduce the residual vibration
for the trajectory shown. During this phase, the carriage acceleration
is zero, so the vibration excited during acceleration decays while its
phase continues to evolve. The duration of the constant-speed phase
thus adjusts the relative phase between the responses induced by
acceleration and deceleration, allowing them to partially cancel at
the end of motion. EE-OPT uses a longer constant-speed phase and a lower peak speed than
MCT. In addition to shaping the residual vibration, traveling at a
lower speed reduces the work against viscous resistance per unit
distance. The resulting reduction in movement energy contributes to
the higher EE achieved by EE-OPT.


Fig.~\ref{fig:movement_time_vs_ee} shows the EE of the three schemes as a function of the movement time $t_m$. As the viscous resistance coefficient $b$ increases, the absolute EE fluctuations become smaller for all three schemes. The higher viscous resistance increases the movement energy and lowers the overall EE level. The residual vibration envelope decays at a rate governed by $\zeta\omega_n$. The EE of EE-OPT generally increases with $t_m$, with a few small local dips. A longer movement time generally allows EE-OPT to use a longer constant-speed phase at a lower peak speed, reducing the movement energy. Adjusting the duration of this phase also changes the relative phase of the vibration responses induced by acceleration and deceleration, allowing them to partially cancel when the carriage stops. For MMT, variations in how these responses combine lead to fluctuations in the settling time and hence in EE. For MCT, the selected trajectory can change abruptly between adjacent values of $t_m$, causing fluctuations in movement energy and EE even when the settling time is zero. Averaged over the sampled movement times, the relative EE deficits of MCT and MMT with respect to EE-OPT are $7.03\%$ and $33.33\%$, respectively, for $b=0.2\,\mathrm{N\,s/m}$, and $7.73\%$ and $39.96\%$, respectively, for $b=10\,\mathrm{N\,s/m}$. The smaller deficits of MCT show that reducing the settling time through trajectory design can bring EE substantially closer to that of EE-OPT. Once the settling time reaches zero, a longer constant-speed phase at a lower peak speed can provide further EE gains by reducing movement energy. These additional gains are comparatively modest in the cases shown.

Fig.~\ref{fig:settling_effect_on_transmit_power} illustrates the impact of residual vibrations on transmit-power allocation. Fig.~\ref{fig:tx_power_fixed_motion} shows the EE-optimal transmit power versus the channel coherence time with and without accounting for settling, while keeping the MA trajectory fixed. Averaged over the plotted values of $T$ and $b$, the pointwise relative increase in transmit power due to settling is $71.23\%$. This increase arises because settling reduces the available transmission time and increases the non-transmission energy cost per unit transmission time, making a higher transmit power preferable for EE maximization. Fig.~\ref{fig:tx_power_joint_motion} shows the corresponding results when the MA motion variables are optimized. In this case, the transmit powers obtained with and without settling are very close, with an average pointwise relative difference of only $0.35\%$. These results demonstrate that MA trajectory optimization can substantially mitigate the impact of residual vibrations on power allocation, yielding transmit-power levels close to those of the reference system without settling.

Fig.~\ref{fig:settling_time_vs_ee} shows the EE of EE-OPT and MCT as a function of the settling time $t_s$ for different movement distances $L$. For both schemes, EE decreases as $t_s$ increases. Under the adopted transmission protocol, residual vibrations after the carriage stops delay the start of data transmission. Suppressing these vibrations can therefore improve EE by shortening the settling time. At a given $t_s$ and with the channel gain held fixed, EE also decreases as $L$ increases. In the cases shown, a longer movement distance increases both the movement time and the movement energy, leaving less time for data transmission while increasing the energy spent on motion.

Figs.~\ref{fig:peak_speed_scheme_comparison} and \ref{fig:acceleration_fraction_scheme_comparison} show EE as a function of $v_p$ and $\rho$, respectively, where $\rho=t_a/(t_a+t_d)$. For fixed $v_p$ and total acceleration/deceleration duration $S=t_a+t_d$, a larger $\rho$ corresponds to a larger deceleration magnitude, while a smaller $\rho$ corresponds to a larger acceleration magnitude. Figs.~\ref{fig:ee_vs_peak_speed} and \ref{fig:ee_vs_acceleration_fraction} show the curves obtained by reoptimizing the remaining variables at each prescribed value of $v_p$ or $\rho$. To further examine the individual effects of these motion variables on EE, Figs.~\ref{fig:ee_vs_peak_speed_fixed} and \ref{fig:ee_vs_acceleration_fraction_fixed} show the corresponding curves with the remaining motion variables held fixed. For a given set of system parameters, fixing all motion variables specifies the same trajectory for all three schemes. The fixed-parameter curves exhibit peaks and valleys at different locations under different parameter settings, reflecting the influence of vibration phase. Reoptimizing the remaining variables allows the trajectory to adapt to the prescribed $v_p$ or $\rho$, which can reduce these EE fluctuations and produce smoother curves.

Figs.~\ref{fig:coherence_time_vs_ee} and \ref{fig:movement_distance_vs_ee} show EE versus the channel coherence time $T$ and the movement distance $L$, respectively. A longer $T$ provides more time for data transmission and gives EE-OPT greater flexibility to adjust the vibration phase or allow vibrations to decay. Consequently, EE increases with $T$, with gradually diminishing gains. In contrast, a larger $L$ generally increases both the movement time and the movement energy consumption, leading to an overall decrease in EE. Furthermore, a larger viscous resistance coefficient $b$ increases the movement energy consumption and thus lowers EE.

	\section{Conclusion} 
	In this paper, we investigate the impact of residual vibrations on the performance of MA communication systems, develop a corresponding vibration model, and derive an upper bound on the settling time. We maximize the system EE by jointly optimizing the MA acceleration, peak speed, and deceleration, together with the transmit power. Furthermore, we derive a sufficient condition ensuring that the residual vibration amplitude falls within the prescribed tolerance by the end of MA motion. Section~\ref{result} provides a detailed numerical analysis of the impact of residual vibrations on system performance.\\


\bibliographystyle{IEEEtran}
\bibliography{ref}


 





\end{document}